\documentclass[%
 reprint,%
 amsmath,%
 amssymb,%
 aps,%
 floatfix,
 superscriptaddress,
 prl,]{revtex4-2}

\usepackage{graphicx}
\graphicspath{{./figs}}
\usepackage{mathtools}
\usepackage{amsmath, amssymb}
\usepackage{dsfont}
\usepackage{bm}
\usepackage[dvipsnames]{xcolor}
\usepackage[colorlinks,%
            pdfusetitle,%
            bookmarksopen=false,%
            urlcolor=Blue,%
            citecolor=Blue,%
            linkcolor=Blue,%
            pdfencoding=auto,%
            psdextra]{hyperref}
\usepackage{physics}
\usepackage{upgreek}
\usepackage{bbm}
\usepackage[normalem]{ulem}
\usepackage{siunitx}
\usepackage{booktabs}
\usepackage{leftindex}

\newcommand{\Sr}{\ensuremath{{}^\text{88}\text{Sr}} }

\newcommand{\trippzero}{\ensuremath{\leftindex^3{P}_0}}
\newcommand{\trippone}{\ensuremath{\leftindex^3{P}_1}}
\newcommand{\tripptwo}{\ensuremath{\leftindex^3{P}_2}}
\newcommand{\singszero}{\ensuremath{\leftindex^1{S}_0}}
\newcommand{\singpone}{\ensuremath{\leftindex^1{P}_1}}
\newcommand{\tripsone}{\ensuremath{\leftindex^3{S}_1}}
\newcommand{\singdtwo}{\ensuremath{\leftindex^1{D}_2}}
\newcommand{\trippzot}{\ensuremath{\leftindex^3{P}_{0,1,2}}}

\newcommand{\ramseyttwo}{\ensuremath{\SI{0.48(2)}{\second}}}
\newcommand{\spinechottwo}{\ensuremath{\SI{0.63(6)}{\second}}}
\newcommand{\rabilongrabi}{\ensuremath{2\pi \times \SI{2.06}{\kilo\hertz}}}
\newcommand{\coherentcycles}{664(5)}

\newcommand{\bestrb}{\ensuremath{0.9999606(14)}}
\newcommand{\bestrbnoye}{\ensuremath{0.9999509(18)}}
\newcommand{\bestrbwye}{\ensuremath{0.9999532(18)}}
\newcommand{\bestrbrabi}{\ensuremath{2\pi \times \SI{5.12}{\kilo\hertz}}}
\newcommand{\rbnoyerabi}{\ensuremath{2\pi \times \SI{4.98}{\kilo\hertz}}}

\newcommand{\ximeasured}{\ensuremath{0.2459(2)}}
\newcommand{\xitheory}{\ensuremath{0.245(2)}}
\newcommand{\xitheoryold}{\ensuremath{0.306}}
\newcommand{\kappatheoryold}{\ensuremath{\SI{-18}{\milli\Hz/(\milli\watt/\centi\meter^2)}}}
\newcommand{\kappatheory}{\ensuremath{\SI{-26.5(3)}{\milli\Hz/(\milli\watt/\centi\meter^2)}}}
\newcommand{\alphatheory}{\ensuremath{\SI{192.8(1)}{\hertz/(\tesla \sqrt{\milli\watt/\centi\meter^2})}}}
\newcommand{\alphatheoryold}{\ensuremath{\SI{198}{\hertz/(\tesla \sqrt{\milli\watt/\centi\meter^2})}}}
\newcommand{\betavalue}{\ensuremath{\SI{-23.38(5)}{\mega\hertz/\tesla^2}}}

\newcommand{\pss}{\ensuremath{0.12(1)}}
\newcommand{\gammass}{\ensuremath{\SI{1.5(2)}{\second^{-1}}}}
\newcommand{\ramandepth}{\ensuremath{1050(70)\,E_{R,813}}}
\newcommand{\gammazo}{\ensuremath{\SI{0.49(2)}{\second^{-1}}}}
\newcommand{\gammato}{\ensuremath{\SI{0.35(3)}{\second^{-1}}}}
\newcommand{\gammazt}{\ensuremath{\SI{1.18(15)}{\second^{-1}}}}
\newcommand{\gammaot}{\ensuremath{\SI{0.13(2)}{\second^{-1}}}}
\newcommand{\gammatransfer}{\ensuremath{\SI{0.76(24)}{\second^{-1}}}}
\newcommand{\etatripptwo}{\ensuremath{0.84(4)}}
\newcommand{\pumpingangle}{\ensuremath{51(6)^{\circ}}}
\newcommand{\gammazotpz}{\ensuremath{\SI{0.51(3)}{\second^{-1}}}}
\newcommand{\gammatotpz}{\ensuremath{\SI{0.34(3)}{\second^{-1}}}}
\newcommand{\gammazttpz}{\ensuremath{\SI{0.74(20)}{\second^{-1}}}}
\newcommand{\gammaottpz}{\ensuremath{\SI{0.26(22)}{\second^{-1}}}}
\newcommand{\gammazoold}{\ensuremath{\SI{0.545(9)}{\second^{-1}}}}
\newcommand{\gammatoold}{\ensuremath{\SI{0.289(12)}{\second^{-1}}}}
\newcommand{\gammaztold}{\ensuremath{\SI{0.469(21)}{\second^{-1}}}}
\newcommand{\gammaotold}{\ensuremath{\SI{0.047(5)}{\second^{-1}}}}

\newcommand{\errorraman}{\ensuremath{1.61 \times 10^{-5}}}
\newcommand{\leakageraman}{\ensuremath{0.84 \times 10^{-5}}}
\newcommand{\noionize}{\ensuremath{0.54(20) \times 10^{-5}}}
\newcommand{\errorfreq}{\ensuremath{0.94 \times 10^{-5}}}

\newcommand{\nbart}{\ensuremath{0.0068(2)}}
\newcommand{\nbarw}{\ensuremath{0.0163(11)}}

\begin{document}

\title{High-fidelity single-qubit gates for optical qubits}

\author{Alec Cao}

\author{Theodor Lukin Yelin}

\author{Alison Weiss}

\author{William J. Eckner}
\altaffiliation[Present address: ]{%
Physikalisch-Technische Bundesanstalt, Bundesallee 100, 38116 Braunschweig, Germany
}%

\author{Nelson Darkwah Oppong}
\altaffiliation[Present address: ]{%
California Institute of Technology, Pasadena, California 91125, USA
}%

\author{Adam M. Kaufman}
\affiliation{%
JILA, University of Colorado and National Institute of Standards and Technology,
and Department of Physics, University of Colorado, Boulder, Colorado 80309, USA
}%

\begin{abstract}
    Qubits encoded in atomic states separated by optical frequencies are an important resource in quantum science.
    However, the control of such optical qubits has lagged behind that of counterparts operating in radiofrequency regimes.
    Here we work to close this gap, demonstrating single-qubit Clifford gates on a register of over 100 strontium optical qubits with fidelity $\mathcal{F}=\bestrb$.
    We perform a detailed study of dominant error sources for optical qubit gates, finding reasonable agreement between experimentally characterized gate performance and analytic error modeling over a wide range of parameters.
    Crucially, we show that this performance does not require state-of-the-art frequency stability, demonstrating $\mathcal{F}=\bestrbnoye$ with widely available, commercial laser technology.
    These results mark a major advance in the control of optical qubits and serve as a stepping stone towards more complex circuit-based state preparation with optical qubits.
\end{abstract}

 \maketitle

Optical qubits~\footnote{We use the term \textit{optical qubits} solely to refer to matter-based qubit encodings (primarily individual atoms and ions) in which the qubit states have a frequency difference at visible or near-visible wavelengths. We distinguish this from \textit{photonic qubits}, which encode the quantum information directly into properties of the electromagnetic field. The latter are not discussed in this work.} play a versatile role in quantum science.
Long-lived optical qubits are foundational to optical atomic clocks, which offer substantial improvements in performance over microwave standards~\cite{aeppli2024clock,marshall2025high,zhang2026liquid,arnold2026lu+,filzinger2026multi} and unlock new sensitivity regimes for probing fundamental physics~\cite{kennedy2020precision, takamoto2020test, lange2021improved, dreissen2022improved, filzinger2023improved}.
In quantum information contexts, optical transitions provide a means by which information can be transferred between different modes within a single atom, enabling operations such as mid-circuit readout~\cite{allcock2021omg,yang2022realizing, lis2023midcircuit, shaw2025erasure}.
Further, optical excitation of Rydberg states is crucial for entanglement generation in neutral atoms~\cite{lib2026velocity, evered2026high, liu2026high}.

\begin{figure*}
    \centering
    \includegraphics{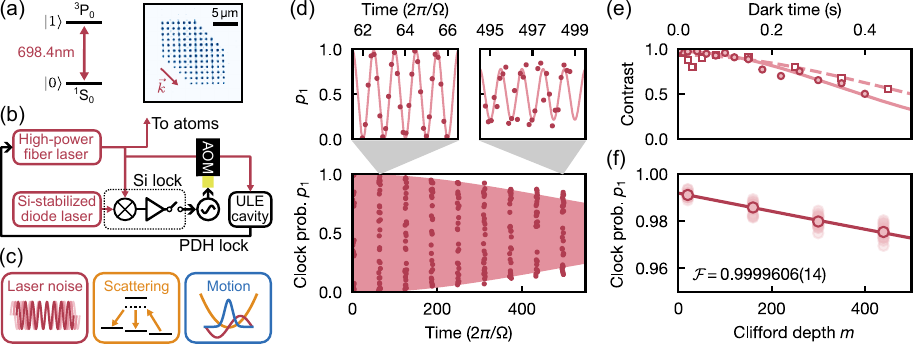}
    \caption{\textbf{High-fidelity operation of a \Sr optical qubit array.}
    (a) (left) The optical qubit is encoded in the $\lambda = \SI{698.4}{\nano\meter}$ clock transition between $\ket{0} \equiv \singszero$ and $\ket{1} \equiv \trippzero$.
    (right) Averaged image of the 114-atom array used for clock excitation; the color scale is saturated for visibility.
    The red arrow indicates the clock beam propagation direction.
    The lattice spacing is $a_{\rm{lat}} = \SI{813.4}{\nano\meter}/\sqrt{2}$, and atoms are placed at every other site of a $23 \times 23$-site region; 15 atoms are removed from each of two corners in order to minimize clock-laser intensity inhomogeneity over the array.
    (b) Simplified diagram of the clock laser setup with a ULE-cavity PDH lock and an optional offset lock (dotted box) to a diode laser inheriting the long-term stability of an ultrastable Si cavity.
    (c) Schematic illustration of dominant errors in manipulating the \Sr optical qubit.
    (d) Rabi oscillations at $\Omega = \rabilongrabi$.
    Top panels are zoom-ins on select regions of the time trace.
    We infer $\coherentcycles$ coherent cycles before a $1/e$ Gaussian decay in oscillation amplitude.
    (e) Contrast over time for Ramsey (circles) and spin-echo (open squares) protocols.
    Solid and dashed lines are corresponding Gaussian fits from which we infer $T_2^*=\ramseyttwo$ and $T_2 = \spinechottwo$.
    (f) Randomized benchmarking showing an inferred single-qubit Clifford fidelity of $\mathcal{F}=\bestrb$.
    Transparent markers are probabilities measured for individual sequences and solid markers are the mean.
    Solid line is the fit used to extract the fidelity.
    These data use a Rabi frequency of $\Omega = \bestrbrabi$.}
    \label{fig:1}
\end{figure*}

Capitalizing on these directions requires high-fidelity control over the relevant optical transitions.
Historically, this has presented a significant challenge, especially in comparison to qubits operating in the radiofrequency (rf) regime.
In terms of single-qubit Clifford gates, rf qubits have routinely achieved error rates in the range of $10^{-4}$--$10^{-5}$ across both atomic~\cite{sheng2018high,nikolov2023randomized,moses2023race} and solid-state~\cite{li2023error,lawrie2023simultaneous,rower2024suppressing,bartling2025universal} platforms, with microwave-driven, trapped-ion gates recently reaching the $10^{-7}$ error level~\cite{smith2025single}.
In contrast, long-lived optical qubits have broadly been limited to $\gtrsim 10^{-3}$ error rates~\cite{pogorelov2021compact,lis2023midcircuit, finkelstein2024universal, zalivako2025towards, caron2026single}, with only a few exceptions reaching the $10^{-3}$--$10^{-4}$ range~\cite{seck2020single, yan2025high}.
This discrepancy largely stems from the much larger frequency scale of optical photons compared to rf, leading to significantly more absolute frequency noise and motional coupling of the driving field.
Motional coupling can be suppressed with deep, tightly confining traps, but at the expense of various deleterious effects such as off-resonant scattering and heating~\footnote{Heating from background effects is generally a much larger consideration for trapped ions where heating rates are often several orders of magnitude larger than for neutral atoms. Background heating can still be present in neutral-atom systems due to mechanisms such as Rayleigh scattering and parametric heating. We do not explicitly explore the effect of background heating in this work, though we note that the heating rate in the current system has been characterized to be roughly $10^{-2}\,\rm{quanta/s}$}.
These core error mechanisms are schematically illustrated in Fig.~\ref{fig:1}(c).

In this Letter, we experimentally realize for the first time optical single-qubit Clifford operations with error rates $<10^{-4}$ in an array of over 100 \Sr atoms.
We show how to characterize dominant error sources and derive closed-form expressions for the expected gate error inferred from randomized benchmarking; measured error rates exhibit reasonable agreement with this analytic modeling over a wide range of experimental parameters.
We highlight the broad applicability of our results by demonstrating that this performance does not require stabilization of the laser to a state-of-the-art cryogenic silicon reference~\cite{matei201715,lewis2026laser}.

The optical qubit is encoded in the \Sr $\lambda = \SI{698.4}{\nano\meter}$ clock transition composed of the states $\ket{0} \equiv \singszero$ and $\ket{1} \equiv \trippzero$.
The atoms are trapped in a single plane of a 3D optical lattice at the \SI{813.4}{\nano\meter} magic wavelength, arranged into the 114-site pattern shown in Fig.~\ref{fig:1}(a) using optical tweezers, and cooled to near the motional ground state with resolved sideband cooling on the $\singszero \leftrightarrow \trippone$ transition.
Clock excitation is enabled by applying magnetic fields $B$ of up to \SI{460}{G}~\cite{taichenachev2006magnetic}, yielding quadratic Zeeman shifts of up to $\abs{\delta_B}  \approx \SI{50}{\kilo\hertz}$.
To achieve clock Rabi frequencies $\Omega \approx 2\pi \times \SI{5}{\kilo\hertz}$, the atoms are exposed to clock laser intensities $I$ which generate a probe shift of up to $\abs{\delta_I} \approx \SI{9}{\kilo\hertz}$.
We measure $\xi^{\rm{(exp)}} = \ximeasured$~\cite{supp}, the figure of merit quantifying the Rabi frequency per unit of systematic frequency shift $\Omega_0/2\pi = \xi \sqrt{\abs{\delta_I \delta_B}}$ relevant for bosonic strontium isotopes~\cite{taichenachev2006magnetic}, where $\Omega = \Omega_0 e^{-\eta^2/2}$ for Lamb--Dicke parameter $\eta$; this is in good agreement with an updated theoretical prediction $\xi = \xitheory$~\cite{supp}.
The clock light comes from a high-power, fiber-laser system which is Pound--Drever--Hall (PDH) locked~\cite{black2011introduction} to an ultralow expansion (ULE) cavity~\cite{supp}; we optionally engage an offset lock to an injection-locked diode laser which inherits the long-term stability of an ultrastable cryogenic Si cavity~\cite{matei201715} [Fig.~\ref{fig:1}(b)].
The Si lock is engaged for most of the presented data except where explicitly noted. 

We begin by investigating the optical qubit coherence in Figs.~\ref{fig:1}(d) and (e).
We show Rabi oscillations at $\Omega =
\rabilongrabi$, from which we infer a Gaussian $1/e$ decay of the oscillation over $\coherentcycles$ cycles.
We additionally perform Ramsey and spin-echo measurements yielding $1/e$ Gaussian $T_2^* = \ramseyttwo$ and $T_2 = \spinechottwo$.
The Ramsey and spin-echo measurements are taken at $B \approx \SI{263}{G}$.
We note that the spin-echo contrast shows a significant dip around dark times of $\SI{30}{\milli\second}$ which we attribute to relative mechanical vibrations of the optical lattice with respect to the clock laser~\cite{supp}.

To quantitatively assess gate performance, we perform single-qubit Clifford randomized benchmarking (RB)~\cite{knill2008randomized}.
For all RB measurements in this work, the 24 single-qubit Cliffords are compiled using $X(\pi/2)$ rotations and virtual-$Z$ rotations tracked in software~\cite{mckay2017efficient}, with an average angle of $\pi/2$ physical rotation per Clifford~\cite{supp}.
The key result of this work is shown in Fig.~\ref{fig:1}(f) where we demonstrate a Clifford fidelity of $\mathcal{F} = \bestrb$, or equivalently a per-Clifford error $r = 1-\mathcal{F} = 3.94(14)\times10^{-5}$, at a Rabi frequency of $\Omega = \bestrbrabi$.
This result marks the highest single-qubit gate fidelity demonstrated for optical qubits, achieving roughly an order of magnitude reduction in error per Clifford~\footnote{The gate compilation used in Ref.~\cite{yan2025high} yields an average angle of $9\pi/8$ physical rotation per Clifford. Considering the error per unit of rotation instead of per Clifford, our result achieves a factor of 4 improvement.} relative to the previous state of the art~\cite{yan2025high}.
It brings optical qubit performance to a level similar to that of the best single-qubit gates realized for any neutral atom encoding~\cite{sheng2018high, nikolov2023randomized, liu2026high}, all of which are driven with rf.
Our results are also comparable to the highest-fidelity Raman-transition single-qubit gates in trapped ions~\cite{moses2023race}, which represent the current state of the art for laser-driven qubit operations.

\begin{figure}
    \centering
    \includegraphics{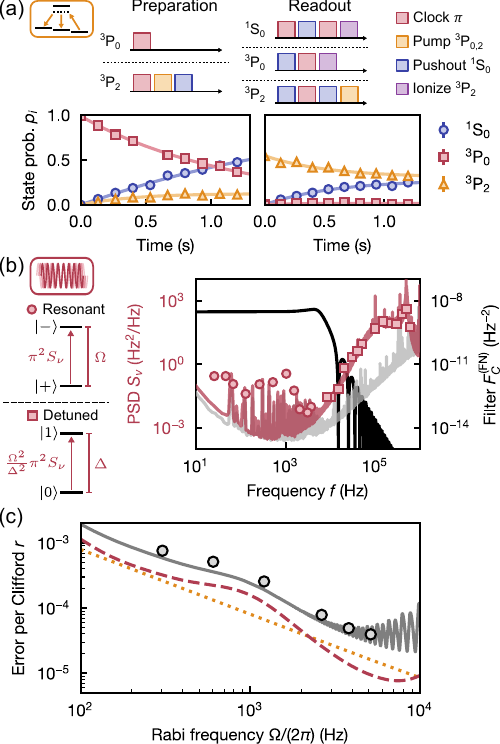}
    \caption{\textbf{Characterizing Raman scattering and frequency noise errors.}
    (a) Raman scattering over time in the lattice.
    We initially prepare atoms in either $\ket{1}$ (left panel) or the $\tripptwo$ manifold (right panel); note that only $\trippzero$ is pumped during the pumping step of the $\tripptwo$ preparation. 
    We use three readout schemes to extract the population of $\ket{0}$ (blue circles), $\ket{1}$ (red squares), or $\tripptwo$ (orange triangles).
    Solid lines show a fit to a rate equation model~\cite{supp}.
    (b) Frequency noise PSD measured with resonant [detuned] spin-locking for offset frequencies $f < \SI{5}{\kilo\hertz}$ (circles) [$f > \SI{5}{\kilo\hertz}$ (squares)].
    The red line shows the PSD inferred from the ULE in-loop PDH error signal, with the measurement noise floor indicated by the gray line.
    The black line shows the frequency-noise filter function $F_C^{(\rm{FN})}$.
    (c) Measured RB error per Clifford for varying Rabi frequencies.
    The orange dotted (red dashed) line shows the error contribution of Raman scattering $r_{\rm{RS}}$ (frequency noise $r_{\rm{FN}}$).
    The solid gray line shows the total of all errors including motional effects.
    }
    \label{fig:2}
\end{figure}

We now move to characterization and modeling of the dominant error sources shown in Fig.~\ref{fig:1}(c).
The first error we consider is Raman scattering of the $\ket{1}$ state due to the trapping light~\cite{dorscher2018lattice, dolde2025direct, kim2025atomic}.
Raman scattering redistributes population within the $\trippzot$ manifold, with population in $\trippone$ decaying quickly to the ground state $\ket{0}$.
Letting indices $0$, $1$ and $2$ denote $\ket{0}$, $\ket{1}$ and the $\tripptwo$ manifold, we use an effective rate equation model depending primarily on four rates $\lbrace \Gamma_{01},\Gamma_{21}, \Gamma_{02}, \Gamma_{12} \rbrace$~\cite{supp} which determine the population dynamics of $p_0$, $p_1$ and $p_2$; $\Gamma_{ij}$ are effective rates of population transfer $j \to i$.
These rates are extracted from measurements of $p_{0,1,2}$ as a function of hold time in the lattice, as shown in Fig.~\ref{fig:2}(a).
We use two preparation protocols for initializing $\ket{1}$ and $\tripptwo$, and three readout methods for obtaining each of the different populations~\cite{supp}.
We find $\Gamma_{01} = \gammazo$, $\Gamma_{21} = \gammato$, $\Gamma_{02} = \gammazt$, $\Gamma_{12} = \gammaot$ at an effective depth of $\ramandepth$, inferred by comparing measured trap frequencies to band-structure calculations, where $E_{R,813}/\hbar = 2\pi \times \SI{3.43}{\kilo\hertz}$ is the single-photon recoil energy of the $\SI{813.4}{\nano\meter}$ optical lattice light.

The error per Clifford from Raman scattering $r_{\rm{RS}}$ is given by~\cite{supp}
\begin{align}
    r_{\rm{RS}} = \frac{1 - e^{- \left( \frac{2\Gamma_{01}}{3} +\frac{\Gamma_{21}}{2} \right) T} + L}{2},
\end{align}
where $T$ is the time per Clifford and $L$ is the leakage rate out of the qubit subspace~\cite{wood2018quantification}.
For the RB parameters used in Fig.~\ref{fig:1}(f), we calculate $L = \leakageraman$ and $r_{\rm{RS}} = \errorraman$.
We note that this leakage affects the fit form for extracting the fidelity from the population decay in RB~\cite{wood2018quantification,supp}, and also makes the specific $\ket{1}$ detection protocol shown in Fig.~\ref{fig:2}(a) critical; without ionizing $\tripptwo$ before detection, we find an increase in inferred fidelity of $\noionize$, consistent with $L$ after accounting for imperfect $\tripptwo$ detection~\cite{supp}.

Next we characterize the frequency noise seen by the atoms.
The noise is described by a power spectral density (PSD) $S_{\nu}(f)$ at offset frequency $f$.
To determine $S_{\nu}$ for $f$ less than our maximum $\Omega/(2\pi)$ of a few kHz, we use the spin-lock technique~\cite{finkelstein2024universal}.
Under a continuous resonant drive with Rabi frequency $\Omega$, the eigenstates of the two-level system are $\ket{\pm} = (\ket{0} \pm \ket{1})/\sqrt{2}$; noise at an offset $f=\Omega/(2\pi)$ can resonantly drive transitions between the eigenstates.
Starting in $\ket{+}$, the survival population decays with rate $\pi^2 S_{\nu}(\Omega/2\pi)$, enabling a measurement of the PSD at $f = \Omega/2\pi$.
A detuned version of the spin-lock technique can be used for larger $f$ above the maximum achievable $\Omega$~\cite{krinner2024diode}.
For continuous drives with a large detuning $\Delta = 2\pi \delta \gg \Omega$, the eigenstates approach the bare $\ket{0}$ and $\ket{1}$ states.
In this case, frequency noise is instead resonant at $f \approx \delta$, with population in the initial state $\ket{0}$ decaying at a rate $\approx (\Omega/\Delta)^2 \pi^2 S_{\nu}(\delta)$.
In practice, for both protocols we perform a more complicated fit of the time dynamics to account for the effects of Raman scattering~\cite{supp}.

\begin{figure*}
    \centering
    \includegraphics{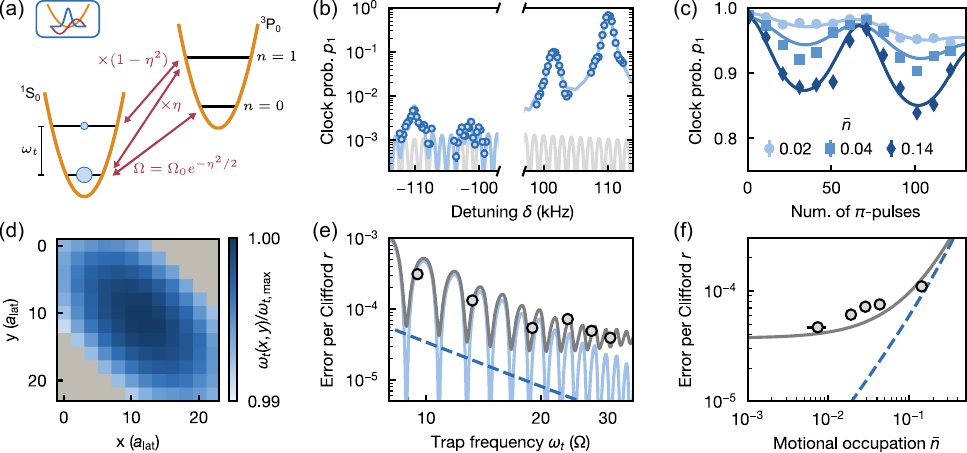}
    \caption{\textbf{Motional effects in optical qubit gates.}
    (a) Schematic of the leading-order motional processes causing gate errors.
    (b) Clock sideband thermometry of in-plane lattice modes.
    We observe coupling of the clock laser to both in-plane modes, but no observable coupling to the out-of-plane mode.
    The gray line shows the expected contribution of the carrier.
    The blue line is a fit from which we extract $\bar{n} = \nbart$ [$\nbarw$] for the higher [lower] trap-frequency mode~\cite{supp}.
    (c) Clock state population $p_1$ after an odd number of $\pi$-pulses for states heated to different average motional occupation $\bar{n}$.
    The $\bar{n}$ are determined from sideband thermometry, and the solid lines show simulations with a fitted Gaussian decay envelope.
    (d) Site-resolved measurement of the more tightly confining trap frequency $\omega_t$ normalized to the maximum.
    Gray sites were not measured.
    (e) and (f) Error per Clifford $r$ as a function of trap frequency $\omega_t$ and motional occupation $\bar{n}$.
    The light blue line is the sideband excitation error $r_{\rm{SB}}$ and the dark blue, dashed line is the thermal averaging error $r_{\rm{TA}}$; the gray line is the total, including the errors shown in Fig.~\ref{fig:2}. 
    }
    \label{fig:3}
\end{figure*}

In Fig.~\ref{fig:2}(b), these spin-lock measurements are schematically illustrated and the inferred PSD is shown.
For comparison, we also show the PSD of the ULE PDH in-loop error signal (red trace).
We find good agreement of the spin-lock measurement with the error signal for $f \gtrsim \SI{10}{\kilo\hertz}$.
At lower $f$, the spin-lock infers substantially more noise than the PDH; this could result from acoustic noise on the ULE cavity, out-of-loop noise added to the laser, or noise on the atomic transition such as that due to magnetic fields~\cite{supp}.

To compute the error per Clifford from frequency noise $r_{\rm{FN}}$, we employ a filter function approach~\cite{supp, green2013arbitrary, day2022limits, jiang2023sensitivity}
\begin{align}
    r_{\rm{FN}} = \frac{2}{3} \pi^2 \int_0^{\infty} \dd f \, S_{\nu}(f) \, F_C^{\rm{(FN)}}(f).
\end{align}
Here $F_C^{\rm{(FN)}}(f)$, shown as the black trace for $\Omega = \bestrbrabi$, is the per-Clifford sensitivity function to frequency noise which accounts for correlations present in RB~\cite{supp}.
The filter function scales in such a way that $r_{\rm{FN}} \sim 1/\Omega$ for white frequency noise.
To evaluate $S_{\nu}(f)$, we interpolate the spin-lock data; we extrapolate $S_{\nu}(f\to 0)$ using a white frequency noise assumption and rely on the in-loop PDH signal for $f$ above the detuned spin-lock measurement range. 
We note that one expects $1/f$ flicker-frequency noise at small $f$, which should be handled by a low-frequency cutoff in the integral.

In Fig.~\ref{fig:2}(c), we show the error per Clifford $r = 1-\mathcal{F}$ as a function of Rabi frequency $\Omega$.
We see a steady improvement in gate fidelity over the range of experimentally accessible $\Omega$, as expected from both Raman scattering and frequency noise.
However, due to the sharp increase in $S_{\nu}$ above $f \sim \SI{10}{\kilo\hertz}$, $r_{\rm{FN}}$ is predicted to reach a minimum around $\Omega \approx 2\pi \times \SI{8}{\kilo\hertz}$ before increasing substantially above that.
Further, we see that the modeled total error begins to oscillate at large $\Omega$ due to motional effects which we now discuss.

Motional effects arise due to the spatial variation of the laser field across the atomic wave packet.
For an atom trapped in a harmonic potential with trap frequency $\omega_t$, this is characterized by the Lamb--Dicke parameter $\eta = \sqrt{\omega_R/\omega_t}$ where $\omega_R/2\pi = h/(2 m \lambda^2) \approx \SI{4.65}{\kilo\hertz}$.
In Fig.~\ref{fig:3}(a), we illustrate the two leading motion-related error processes relative to an ideal qubit encoded solely in the harmonic oscillator $n=0$ ground state.
The first error is caused by off-resonant excitation of the motional sidebands, which changes the motional state of the atom.
The second error stems from non-zero initial temperature, which leads to thermal averaging over different carrier transitions with an $n$-dependent Rabi frequency.

To characterize both the trap frequency $\omega_t$ and average initial motional occupation number $\bar{n}$, we perform clock sideband spectroscopy, as shown in Fig.~\ref{fig:3}(b).
Due to a small angle between the in-plane lattice beam and clock beam propagation directions, we find that the clock couples to both in-plane motional modes, though much more dominantly to the more tightly confining direction.
From the relative amplitudes of the red and blue sidebands~\cite{diedrich1989laser, monroe1995resolved, leibfried2003quantum}, we extract the initial average motional occupation of the higher [lower] trap frequency mode to be $\bar{n} = \nbart$ [$\nbarw$]~\cite{supp}.
We do not observe any measurable coupling to the out-of-plane direction. 
For all error modeling, we only consider the dominant coupling to the single, larger-trap-frequency in-plane mode.
In Fig.~\ref{fig:3}(d), we show a site-resolved measurement of the larger trap frequency which shows a fractional standard deviation of $\approx 0.2\%$; the sideband excitation error modeling is averaged over this spatial variation.

In Fig.~\ref{fig:3}(e), we examine the Clifford error $r$ for varying trap frequency $\omega_t$.
Theoretically, we find that the error inferred in our RB protocol is expected to exhibit oscillations with respect to the motional phase $\omega_t T$ per Clifford due to coherent interference of the sideband excitation between pulses~\cite{supp}; explicitly, the sideband excitation error $r_{\rm{SB}}$ is described by
\begin{align}
    r_{\rm{SB}} = \frac{\eta^2 \Omega^2}{6} F_C^{\rm{(SB)}} \left( \frac{\omega_t}{2\pi}\right).
\end{align}
The non-monotonicity of the experimental data is suggestive of this coherent effect, though the data are not sampled finely enough to resolve the oscillations.
Note that the sideband excitation filter function $F_C^{\rm{(SB)}}$ is slightly modified from the case of frequency noise $F_C^{\rm{(FN)}}$~\cite{supp}.
In the resolved-sideband regime $\omega_t \gg \Omega$, the decay envelope of the error scales as $r_{\rm{SB}} \sim (\eta \Omega/\omega_t)^2 \sim \eta^6 (\Omega/\omega_R)^2$.

We next highlight the thermal averaging effect by performing measurements varying $\bar{n}$, achieved by applying additional $\singszero \leftrightarrow \trippone$ sideband cooling along the out-of-plane direction which heats the in-plane mode due to spontaneous emission.
The motional-state-dependent Rabi frequency is shown in Fig.~\ref{fig:3}(c) where beating at the difference frequency $\eta^2 \Omega$ between $n=0$ and $n=1$ is observed, with the amplitude roughly given by $\bar{n}$~\cite{supp}.
In Fig.~\ref{fig:3}(f), we show the error per Clifford for varying $\bar{n}$.
We model the error contribution from thermal averaging $r_{\rm{TA}}$ using the expected form for averaging over random coherent rotation errors~\cite{pedersen2007fidelity}, from which we obtain the following result for our virtual-$Z$ compilation~\cite{supp}
\begin{align}
    r_{\rm{TA}} = \frac{\pi^2}{18} \eta^4 \bar{n} (2\bar{n} + 1).
\end{align}
For the relevant regime of $\bar{n} \ll 1$, the error varies as $r_{\rm{TA}} \sim \eta^4 \bar{n}$.

\begin{figure}[t!]
    \centering
    \includegraphics{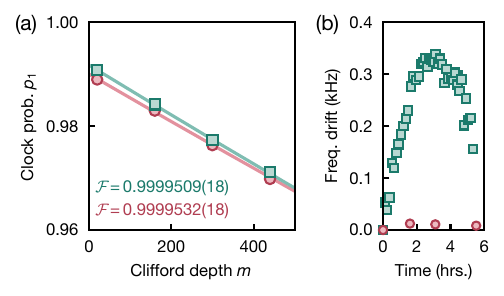}
    \caption{\textbf{High-fidelity optical qubit randomized benchmarking without an ultrastable reference cavity.}
    (a) RB measurements with (red circles) and without (teal squares) referencing the laser to the Si cavity.
    Solid lines show the fit used to infer the fidelity numbers displayed in the lower left corner.
    (b) Measured frequency drift of the laser relative to the atoms during the RB experiments shown in panel (a).
    }
    \label{fig:4}
\end{figure}

So far, all results have been obtained with the lock to the ultrastable Si cavity engaged.
However, analyzing $r_{\rm{FN}}$ for various frequency bands shows that only a few percent of the error arises from noise at offsets $f < \SI{100}{\hertz}$~\cite{supp} where Si is expected to substantially out-perform the ULE~\cite{yan2025high}.
Given this, in Fig.~\ref{fig:4} we compare RB measurements taken with and without the Si-cavity lock engaged.
We achieve $\mathcal{F} = \bestrbnoye$ without Si at the same experimental conditions where we obtain $\mathcal{F} = \bestrbwye$ with the Si lock engaged; we suspect that the fidelity of the data with the Si lock is slightly lower than in Fig.~\ref{fig:1}(f) due to a slightly different Rabi frequency $\Omega = \rbnoyerabi$, where $r_{\rm SB}$, which varies rapidly with $\Omega \sim 1/T$, is larger.

For the data without the Si cavity, we recalibrate the laser frequency roughly every 8~minutes to minimize static detuning errors caused by the much faster drift rate of the ULE; for more typical linear cavity drift dynamics~\cite{supp}, it should be possible to suppress this error without such a high rate of recalibration by applying a known drift compensation to the laser.
The Ramsey coherence time without the Si lock is roughly $T_2^* \approx \SI{80}{\milli\second}$~\footnote{This coherence measurement ``without Si'' still employs a slow digital tracking of Si to avoid the effects of the ULE cavity drift during the measurement. The tracking has an update rate of roughly \SI{1.5}{\hertz}. The RB measurements without Si do not use this tracking.}.
Finally, we note that we have maintained $\mathcal{F} > 0.9999$ without Si for 20\,hours, with a laser frequency calibration every 16\,minutes and no recalibration of the Rabi frequency~\cite{supp}.

In summary, we have demonstrated a new state of the art for single-qubit manipulation of optical qubits, reaching error rates $<10^{-4}$.
We anticipate that an error rate $\approx 1 \times 10^{-5}$ should be attainable with further frequency-noise suppression and blue-detuned, magic-wavelength lattices, such as at $\SI{389.9}{\nano\meter}$ for Sr~\cite{takamoto2009prospects}.
The latter allow for a reduction of motional errors with more tightly confining traps while tending to minimize Raman scattering in deep traps as the atoms sit at the trap intensity nulls.
Our results provide a starting blueprint for optimizing optical-qubit gate performance in other neutral atom and ion systems; for instance, fermionic isotopes of divalent atoms could realize similarly high gate fidelities at much smaller Zeeman and probe shifts.

A major outlook for this work is achieving high-fidelity optical-qubit gates in other trapping architectures, in particular tweezer arrays of divalent atoms~\cite{madjarov2019atomic, young2020half, lis2023midcircuit}.
Such architectures naturally open the door to spatial selectivity of the demonstrated gates, for instance by using a zoned architecture with atomic transport~\cite{bluvstein2022quantum}.
We anticipate that $\lesssim 10^{-4}$ error rates should be achievable in tweezers, though with more Raman scattering at a given level of motional error.
One possible avenue to overcome this, with the added benefit of speeding up gate times, is to work at larger $\Omega$ beyond the resolved sideband regime with tailored pulses that suppress motional errors~\cite{lis2023midcircuit, zhang2024recoil, vandamme2025motion}; achieving comparable fidelities with such techniques may require further reduction of both laser frequency and intensity noise.
Among other things, combining the high-fidelity single-qubit gates demonstrated here with high-fidelity Rydberg entangling gates~\cite{lib2026velocity, evered2026high, liu2026high} in a fully programmable tweezer array of optical qubits opens the door to a new generation of entanglement-enhanced optical tweezer clocks~\cite{cao2024multi, finkelstein2024universal}.

\indent
\textbf{Acknowledgments.} 
We acknowledge fruitful discussions with D.~Kedar and L.~Yan.
We thank S.~Agrawal, M.~N.~Frankel, Z.~Z.~Hu, K.~Kim, S.~Kraus, D.~Lee, Y.~H.~Lee, B.~Lewis, M.~Miklos, Y.~M.~Tso, W.~Warfield, Y.~A.~Yang, K.~Zhou and J.~Ye for contributions and assistance with the Si-referenced clock laser system, as well as M.~A.~Norcia, N.~Schine, and A.~W.~Young for earlier contributions to the experiment.
We are grateful to R.~Kaubruegger and K.~Kim for careful readings of the manuscript.
This material is based upon work supported by the Army Research Office (W911NF-22-1-0104), U.S. Department of Energy, Office of Science, National Quantum Information Science Research Centers, Quantum Systems Accelerator (Award No. DE-SCL0000121), NSF Quantum Leap Challenge Institute Award 2552714, Physics Frontier Center PHY-2317149, and the National Institute of Standards and Technology. 
We also acknowledge funding from Lockheed Martin.
A.~C. and A.~W. acknowledge support from the NSF Graduate Research Fellowship Program (Grant No. DGE2040434).

\indent
\textbf{AI Use Disclosure.} 
During the preparation of this manuscript, the authors made use of Anthropic Claude Opus 5/5.5/5.6 and Google Gemini 4 Neon.
The authors used these models to assist with mathematical derivations for the error modeling, generation of experimental control and data analysis code, and editing of the manuscript for clarity.
The authors take full responsibility for the accuracy and integrity of the final content.

\indent
\textbf{Competing Interests.} 
N.~D.~O. and A.~M.~K. are affiliated with Google Quantum AI.

\let\oldaddcontentsline\addcontentsline
\renewcommand{\addcontentsline}[3]{}
\bibliography{clockrefs.bib}
\let\addcontentsline\oldaddcontentsline

\clearpage

\begin{center}
    \textbf{\large Supplementary Material}
\end{center}

\tableofcontents
\addtocontents{toc}{\protect\setcounter{tocdepth}{3}}

\setcounter{figure}{0}
\setcounter{equation}{0}
\renewcommand{\thefigure}{S\arabic{figure}}
\renewcommand{\thetable}{S\arabic{table}}
\renewcommand{\theequation}{S\arabic{equation}}

\section{Clock laser system}

\label{sec:laser}

Here we provide a detailed description of our clock laser system.
We use a high-power fiber amplifier and sum-frequency generation (SFG) system (Precilaser FL-SF-698-4-CW) which is seeded by low-noise fiber seed lasers at \SI{1064.1}{\nano\meter} (NKT Koheras Basik Y10) and \SI{2032.5}{\nano\meter} (Precilaser FL-SF-2032-S).
This system outputs up to \SI{4}{\watt} at the clock wavelength of \SI{698.4}{\nano\meter}.
A small fraction of light is coupled into a fiber and Pound--Drever--Hall (PDH) locked to a ULE cavity (Menlo Systems ORC-Cylindric) with a specified finesse $>2 \times 10^5$.
We perform noise cancellation on this fiber link~\cite{ma1994delivering}, and the ULE cavity is located inside an acoustically isolated, temperature-stabilized enclosure (Herzan AEK-2002).
The PDH lock uses an analog loop filter (Toptica FALC pro) which performs fast feedback on a fiber acousto-optic modulator (AOM) for the \SI{2}{\micro\meter} seed and slow feedback to a piezo for the \SI{1}{\micro\meter} seed.

Details of the Si reference cavity and its stability transfer to the strontium clock wavelength are discussed elsewhere~\cite{matei201715, oelker2019demonstration, yan2025high}.
The stabilized light seeds an injection-locked diode laser which is delivered to our experiment via a \SI{50}{\meter}, noise-canceled fiber.
We stabilize the beatnote between light from our clock laser and this Si-stabilized reference light using a digital controller (Thorlabs DSC) which drives the analog frequency modulation port of the rf source (Wieserlabs FlexDDS-NG Dual) which sets the offset frequency of our laser relative to the ULE resonance.
The gain of the beatnote lock is kept small as the Si reference primarily aids with long-term frequency stability, only providing lower absolute frequency noise than the ULE at relatively low frequency offsets $f \lesssim \SI{100}{\hertz}$~\cite{yan2025high}.

The high-power, frequency-stabilized light is delivered to the atoms over a noise-canceled photonic crystal fiber (PCF) patch cord (Alphanov LMA-PM-15).
We observe a $\approx \SI{30}{\hertz}$ oscillation of the in-plane lattice with respect to the clock laser phase.
Because of this, the reference point of the PCF noise cancellation is taken to be a reference mirror fixed to the monolithic mount which holds the in-plane lattice mirrors; this effectively stabilizes the phase of the clock laser at the point of the reference mirror, which correlates highly with the frame of the atoms~\cite{falke2012delivering}.
Indeed, we find this drastically suppresses the noise seen by the atoms.
Without stabilizing to this reference, the spin-echo contrast vanishes at dark times around \SI{30}{\milli\second}.
With the light stabilized to the reference, we observe a residual $\approx 20\%$ contrast reduction as seen in Fig.~\ref{fig:1}(e).

Clock pulses are generated using an AOM (Intraaction ATM-1531A1) driven by a second channel of the rf source (Wieserlabs FlexDDS-NG Dual) used for the cavity offset.
The rf pulse is roughly shaped to have a linear Rabi frequency ramp, and corresponding quadratic frequency ramp to account for the probe shift, over \SI{200}{\nano\second} using an arbitrary waveform generator (Spectrum DN2.663-04) for analog amplitude and frequency modulation.
We note that the natural rise time of the AOM for our beam size is roughly \SI{150}{\nano\second}, and the ramping was only carefully characterized for longer ramps of duration $>\SI{3}{\micro\second}$. 
Longer pulse ramps are expected to reduce the error from off-resonant sideband excitation by reducing the spectral power of the drive at the trap frequency; we leave a systematic exploration of this possibility to future work.
We use a digital servo (Red Pitaya STEMlab 125-14) feeding back to the pulse-generating AOM in order to stabilize the laser intensity during the pulses, with the controller output held between pulses and during ramps.
For some of the RB data, we employ an additional intensity noise eater prior to the pulse-generating AOM, though we note that this was not in place for the highest-fidelity RB dataset shown in Fig.~\ref{fig:1}(f).

\begin{figure*}
    \centering
    \includegraphics{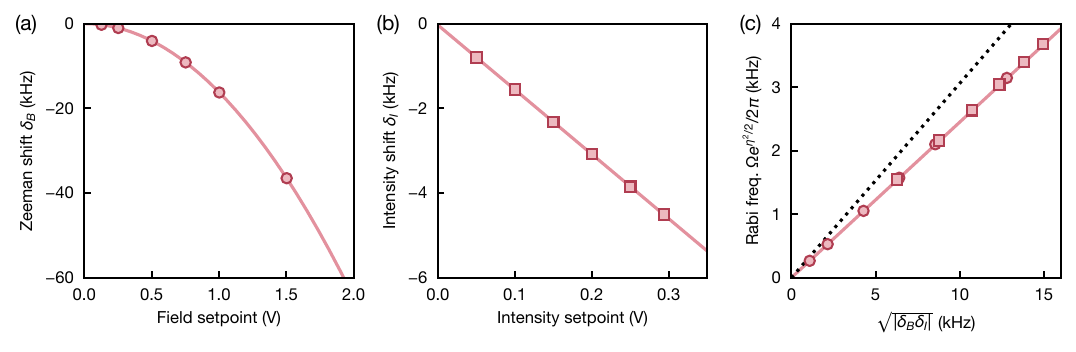}
    \caption{\textbf{Quadratic Zeeman shift, probe intensity shift and Rabi frequency on the clock transition.}
    (a)~Measured quadratic Zeeman shift $\delta_B$ as a function of magnetic field servo voltage setpoint.
    Assuming a shift of $\beta = \SI{-23.38(5)}{\mega\hertz/\tesla^2}$~\cite{bothwell2019jila, boyd2007nuclear, lu2022theoretical}, we find a calibration of $\SI{263.0(3)}{G/\volt}$.
    (b)~Measured probe shift $\delta_I$ as a function of clock laser intensity servo voltage setpoint.
    Assuming a shift of $\kappa = \kappatheory$~\cite{nishida2026spatially, kiruga2026portal}, we find a calibration of $5.75(7)\times10^5\,\SI{}{(\milli\watt/\centi\meter^2)/\volt}$.
    (c)~Measured Rabi frequency $\Omega e^{\eta^2/2}/2\pi$ as a function of $\sqrt{\abs{\delta_B \delta_I}}$.
    We find a slope $\xi^{\mathrm{(exp)}} = \ximeasured$, which can be compared with the theoretically expected slope for perfectly aligned polarization $\xi = \alpha/\sqrt{\beta \kappa} = \xitheory$ (red line) using the updated $\kappa$ and $\alpha$ parameters.
    We also show the historical theoretical slope $\xi = 0.306$ (black dotted line) from Ref.~\cite{taichenachev2006magnetic}.}
    \label{fig:shifts}
\end{figure*}

\section{Controlling the clock transition}

The $\singszero \leftrightarrow \trippzero$ transition is strictly forbidden due to the total electron angular momentum $J=0 \to J=0$ selection rule.
For bosonic, divalent-atom isotopes which lack nuclear spin, the standard method for driving this transition is application of an external magnetic field $B$ which partially mixes the $\trippone$ state into $\trippzero$~\cite{taichenachev2006magnetic}.
By further applying relatively high clock laser intensities $I$, we achieve Rabi frequencies of up to $\Omega \approx 2\pi \times \SI{5}{\kilo\hertz}$.
In this work, the maximum field used is $B \approx \SI{460}{G}$ and the maximum intensity used is $I \approx 3.4 \times 10^5\,\SI{}{\milli\watt/\centi\meter^2}$.

We do not directly calibrate the applied field and intensity at the atoms.
Instead we measure the quadratic Zeeman shift $\delta_B = \beta B^2$ and probe intensity shift $\delta_I = \kappa I$ as a function of control voltages which are linearly related to $B$ and $I$.
These measurements are shown in Fig.~\ref{fig:shifts}(a) and (b).
We then infer the value of $B$ and $I$ at an applied voltage based on the measured $\delta_B$ and $\delta_I$ using known values of $\beta$ and $\kappa$.
There is good experimental~\cite{boyd2007nuclear,bothwell2019jila} and theoretical~\cite{lu2022theoretical} agreement on the value of $\beta = \betavalue$.
In contrast, $\kappa$ is challenging to measure experimentally due to difficulty in accurately determining the laser intensity at the atoms; given this we solely rely on the theoretical value.
This value has been most commonly reported as $\kappa=\kappatheoryold$~\cite{taichenachev2006magnetic}; we assume a more recently reported theoretical value $\kappa = \kappatheory$~\cite{nishida2026spatially} based on currently available polarizability data~\cite{kiruga2026portal}.

While we do not directly measure $\beta$ or $\kappa$, we can perform a consistency check by also measuring the Rabi frequency $\Omega_0$ as a function of $\delta_B$ and $\delta_I$.
The Rabi frequency is given by $\Omega_0/2\pi = \alpha B \sqrt{I} \cos \theta = \xi \sqrt{\abs{\delta_I \delta_B}} \cos \theta$~\cite{taichenachev2006magnetic}, with $\theta$ the angle between the laser polarization and the quantization axis.
We will assume $\theta = 0$, though we note that we have not explicitly characterized this in the experiment.
$\xi = \alpha/\sqrt{\kappa \beta}$ is a figure of merit describing the amount of Rabi frequency obtained per unit of systematic frequency shift from the applied $B$ and $I$.
The theoretical value of $\alpha$ has been historically reported as $\alpha = \alphatheoryold$~\cite{taichenachev2006magnetic}.
Recent work with clock excitation of bosonic Hg has considered the additional effect of $\singpone$ coupling~\cite{zyskind2026observation}.
This reduces the value of $\alpha$ by a factor of $1 - \Delta_{\trippone-\trippzero}/\Delta_{\singpone-\trippzero}$~\cite{boyd2007nuclear} compared to the case only accounting for $\trippone$ coupling, from which we find $\alpha = \alphatheory$; here $\Delta_{\trippone-\trippzero}$ ($\Delta_{\singpone-\trippzero}$) is the energy difference between $\trippone$ ($\singpone$) and $\trippzero$.
Taking into account these updates to $\kappa$ and $\alpha$, we find $\xi = \xitheory$, compared to the historical value $\xi = \xitheoryold$~\cite{taichenachev2006magnetic}.
These two slopes are plotted in Fig.~\ref{fig:shifts}(c) as the solid red and dotted black lines respectively.

In the experiment, we measure a reduced Rabi frequency $\Omega = \Omega_0 e^{-\eta^2/2}$, where $\eta$ is the Lamb--Dicke parameter, due to the spatial extent of the atoms.
In Fig.~\ref{fig:shifts}(c) we plot the experimentally measured $\Omega e^{\eta^2/2}$ to account for this reduction.
We find good agreement of the data with the updated theory; the mean of independent fits (not shown) to the varying $B$ and $I$ datasets yields $\xi^{\rm{(exp)}} = \ximeasured$, where the error reflects the half-difference between the two fits which is much larger than the statistical fit uncertainty.
We note that this error does not account for major systematic biases, in particular a possible non-zero angle $\theta$ of the laser polarization relative to the magnetic field.
An angle $\theta$ up to $5^\circ$ would imply a true value of $\xi$ up to 0.4\% larger than the reported value $\xi^{(\rm{exp})}$, which would still be in agreement with $\xi$ at the current level of theoretical uncertainty.
In the future, repeating this measurement while explicitly varying $\theta$ would allow proper characterization of such a possible bias.

\section{Details on RB implementation}

Here we discuss in detail our implementation of standard Clifford RB.
As mentioned in the main text, we compile Cliffords in terms of $X(\pi/2)$ pulses and virtual $Z$ gates, yielding an average of $\pi/2$ of physical rotation per gate~\cite{mckay2017efficient}.
Here $X(\theta) = e^{-i \sigma_x \theta/2}$, with corresponding forms for $Y$ and $Z$.
The decomposition of Cliffords into physical $X$-pulses and virtual-$Z$ rotations is shown in Table~\ref{tab:virtualz_cliffords}.
In practice, implementation on the experiment is achieved by performing operations from the set $\lbrace X(\pm\pi/2), Y(\pm\pi/2) \rbrace$, controlled by the phase of the rf driving the AOM.
Which phase is chosen for a given pulse is determined by all the virtual-$Z$ rotations applied before that pulse.
There is a wait time of $t_w = \SI{1.7}{\micro\second}$ between successive $\pi/2$ pulses accounting for the finite AOM turn-on, with the exact inter-pulse timing having pulse-to-pulse jitter of a few hundred \SI{}{\nano\second} due to the pulse waveform generator; we do not include this jitter in the error modeling.

\begin{table}
    \centering
    \begin{tabular}{cccc}
        \toprule
        Axis $\hat{n}$ & Angle $\theta$ & Decomposition & $N_X$ \\
        \midrule
        --- & $0$ & $I$ & 0 \\
        \midrule
        $\hat{x}$ & $\pi$ & $X(\pi/2)\,X(\pi/2)$ & 2 \\
        $\hat{y}$ & $\pi$ & $Z(\pi)\,X(\pi/2)\,X(\pi/2)$ & 2 \\
        $\hat{z}$ & $\pi$ & $Z(\pi)$ & 0 \\
        \midrule
        $\hat{x}$ & $\pi/2$ & $X(\pi/2)$ & 1 \\
        $\hat{x}$ & $-\pi/2$ & $Z(\pi)\,X(\pi/2)\,Z(\pi)$ & 1 \\
        $\hat{y}$ & $\pi/2$ & $Z(\pi/2)\,X(\pi/2)\,Z(-\pi/2)$ & 1 \\
        $\hat{y}$ & $-\pi/2$ & $Z(-\pi/2)\,X(\pi/2)\,Z(\pi/2)$ & 1 \\
        $\hat{z}$ & $\pi/2$ & $Z(\pi/2)$ & 0 \\
        $\hat{z}$ & $-\pi/2$ & $Z(-\pi/2)$ & 0 \\
        \midrule
        $(\hat{x}+\hat{y})/\sqrt{2}$ & $\pi$ & $Z(\pi/2)\,X(\pi/2)\,X(\pi/2)$ & 2 \\
        $(\hat{x}-\hat{y})/\sqrt{2}$ & $\pi$ & $Z(-\pi/2)\,X(\pi/2)\,X(\pi/2)$ & 2 \\
        $(\hat{y}+\hat{z})/\sqrt{2}$ & $\pi$ & $Z(\pi)\,X(\pi/2)$ & 1 \\
        $(\hat{y}-\hat{z})/\sqrt{2}$ & $\pi$ & $X(\pi/2)\,Z(\pi)$ & 1 \\
        $(\hat{x}+\hat{z})/\sqrt{2}$ & $\pi$ & $Z(\pi/2)\,X(\pi/2)\,Z(\pi/2)$ & 1 \\
        $(\hat{x}-\hat{z})/\sqrt{2}$ & $\pi$ & $Z(-\pi/2)\,X(\pi/2)\,Z(-\pi/2)$ & 1 \\
        \midrule
        $(\hat{x}+\hat{y}+\hat{z})/\sqrt{3}$ & $2\pi/3$ & $Z(\pi/2)\,X(\pi/2)$ & 1 \\
        $(\hat{x}+\hat{y}-\hat{z})/\sqrt{3}$ & $2\pi/3$ & $X(\pi/2)\,Z(-\pi/2)$ & 1 \\
        $(\hat{x}-\hat{y}-\hat{z})/\sqrt{3}$ & $2\pi/3$ & $Z(-\pi/2)\,X(\pi/2)$ & 1 \\
        $(\hat{x}-\hat{y}+\hat{z})/\sqrt{3}$ & $2\pi/3$ & $X(\pi/2)\,Z(\pi/2)$ & 1 \\
        $(-\hat{x}+\hat{y}+\hat{z})/\sqrt{3}$ & $2\pi/3$ & $Z(\pi)\,X(\pi/2)\,Z(-\pi/2)$ & 1 \\
        $(-\hat{x}+\hat{y}-\hat{z})/\sqrt{3}$ & $2\pi/3$ & $Z(\pi/2)\,X(\pi/2)\,Z(\pi)$ & 1 \\
        $(-\hat{x}-\hat{y}+\hat{z})/\sqrt{3}$ & $2\pi/3$ & $Z(-\pi/2)\,X(\pi/2)\,Z(\pi)$ & 1 \\
        $(-\hat{x}-\hat{y}-\hat{z})/\sqrt{3}$ & $2\pi/3$ & $Z(\pi)\,X(\pi/2)\,Z(\pi/2)$ & 1 \\
        \bottomrule
    \end{tabular}
    \caption{\textbf{Single-qubit virtual-$Z$ Clifford compilation for randomized benchmarking.}
    Decomposition of the 24 single-qubit Clifford gates into the virtual-$Z$ gate set
    $\{X(\pi/2),\, Z(\pi/2),\, Z(-\pi/2),\, Z(\pi)\}$, where $X(\pi/2)$ is the only physical pulse
    and the $Z(\theta)$ are implemented virtually as frame updates. 
    Each Clifford is listed as a rotation
    $R_{\hat{n}}(\theta) = \exp(-i\theta\,\hat{n}\cdot\vec{\sigma}/2)$ by angle $\theta$ around axis $\hat{n}$, up to a global phase.
    Decompositions are written in operator order (rightmost gate applied first).
    $N_X$ is the number of physical $X(\pi/2)$ pulses to implement each Clifford, with an average of one per Clifford.}
    \label{tab:virtualz_cliffords}
\end{table}

For the RB experiments, the atoms begin in $\ket{0}$ and we calculate the recovery Clifford to drive the final state to $\ket{1}$.
We measure the recovered clock population $p_1$ for four different Clifford depths $m \in  \lbrace 20, 160, 300, 440\rbrace$, averaged across 20 random sequences at each depth.
For each sequence, we run 100 experimental repetitions with typical post-rearrangement fill fractions of $\approx 91\%$ across the 114-site array.

Due to a bug in the intensity servo used during clock pulses, we intermittently observe large, prolonged upward spikes in the intensity of the pulses when disengaging the hold.
To prevent this technical bug from impacting the observed gate fidelity, we monitor the pulses on a digital oscilloscope (Picoscope 4824A) and flag repetitions in which at least one of these spikes was detected.
Flagged experimental repetitions are then excluded from the analysis.
The spike detection threshold was set to be much larger than the typical intensity fluctuations present without the bug.
For the largest Rabi frequency data explored, the threshold corresponded to a $\approx 1.5\%$ increase in pulse area.
In contrast, we observe a Gaussian pulse-area distribution with a standard deviation of $\approx 0.05\%$ in runs without a spike.
Thus the spike detection only removes runs with a bug, and negligibly impacts the error contribution from typical intensity noise on our data.
All RB data points were averaged over at least 50 successful repetitions.

\section{State preparation and detection}

Atoms are imaged by driving the $\singszero \leftrightarrow \singpone$ \SI{461}{\nano\meter} transition and collecting fluorescence for \SI{150}{\milli\second}.
During the image, we turn on \SI{679}{\nano\meter} and \SI{707}{\nano\meter} repumping beams which drive population in $\trippzero$ and $\tripptwo$ back to $\singszero$; this is required for high-fidelity imaging due to decay from $\singpone$ via an intermediate $\singdtwo$ state.

To solely detect population in $\ket{1} = \trippzero$, we use the following procedure.
First we temporarily lower the lattice depth and turn on a strong pulse of the \SI{461}{\nano\meter} light to remove $\ket{0} = \singszero$ atoms, which has previously been characterized to remove ground-state atoms with probability 0.9999(1)~\cite{cao2024multi}. 
After this, we perform a clock $\pi$-pulse to bring the $\ket{1}$ population down to the ground state.
Before taking the image, we turn on a \SI{317}{\nano\meter} UV beam for $>\SI{1.5}{\milli\second}$ in order to ionize and remove any population accumulated in $\tripptwo$.
The typical $1/e$ ionization time was $\tau_{\rm{ion}}<\SI{0.2}{\milli\second}$, but for some datasets $\tau_{\rm{ion}}$ was substantially longer due to degradation of the UV power; the ionization pulse was always adjusted to maintain a duration of at least $5\tau_{\rm{ion}}$.

For measurements of Raman scattering, we employ additional state preparation and detection methods as shown in Fig.~\ref{fig:2}(a).
We prepare atoms in the $\tripptwo$ manifold by first driving a clock $\pi$-pulse which transfers atoms from $\ket{0}$ to $\ket{1}$, and then applying a $\SI{679}{\nano\meter}$ pumping beam. This distributes population between $\tripptwo$ and the ground state (via $\trippone$) based on the branching ratio of $\tripsone$; the ground state is then removed to leave only atoms in $\tripptwo$.
For detection of $\ket{0}$, we apply essentially the same sequence as for detection of $\ket{1}$ but with an additional clock $\pi$-pulse before pushing out the ground state.
For detection of $\tripptwo$, we push out both the ground and clock states sequentially, and then repump the $\tripptwo$ population back to the ground state without ever applying the ionization pulse.

\section{Raman scattering characterization}

The rate equations we use to model the population dynamics under Raman scattering are given by
\begin{align}
    \begin{split}
        \dot{p}_0 &= \Gamma_{01} p_1 + \Gamma_{02} p_2 \\
        \dot{p}_1 &= - \left( \Gamma_{01} + \Gamma_{21} \right) p_1 + \Gamma_{12} p_2 \\
        \dot{p}_2 &= - \left( \Gamma_{02} + \Gamma_{12} \right) p_2 + \Gamma_{21} p_1.
    \end{split}
    \label{eq:rateeqs}
\end{align}
We note that this is a simplified model which ignores the dependence of the Raman scattering rate on the magnetic sublevel $m_J$.
In principle, a fit of just the $\ket{1}$-preparation allows for the extraction of all four scattering rates.
In practice, the relatively small amount of population in the $\tripptwo$ manifold throughout the dynamics limits the precision with which $\Gamma_{02}$ and $\Gamma_{12}$ can be determined.
It is because of this that we supplement the Raman scattering measurements in Fig.~\ref{fig:2}(a) with a $\tripptwo$-manifold preparation procedure.

The scattering rates $\Gamma_{02}$ and $\Gamma_{12}$ should be interpreted as effective scattering rates out of $\tripptwo$ averaged over a given $m_J$ distribution.
We are specifically interested in the distribution that is generated by Raman scattering of $\ket{1}$; since our lattice is predominantly polarized along the quantization axis~\cite{young2022tweezer}, this is a distribution where 40\% (60\%) of the population is in $m_J=0$ ($\abs{m_J}=1$), with no occupation of $\abs{m_J}=2$.
However, the polarization of the \SI{679}{\nano\meter} pumping beam used for the $\tripptwo$-manifold preparation was not well aligned to the quantization axis, allowing for a significant initial occupation of $\abs{m_J}=2$.
This tends to cause the rates $\Gamma_{02}$ and $\Gamma_{12}$ to be systematically underestimated if we fit the $\tripptwo$-manifold preparation data using Eqs.~\eqref{eq:rateeqs}.

Given this, the data shown in Fig.~\ref{fig:2}(a) are instead fit to a slightly more complicated set of rate equations which model the variation in scattering rate with $m_J$.
Under the approximation that the Raman scattering is dominated by the intermediate $5s6s\tripsone$ state, the relative scattering rates of different $m_J$ levels are fixed by Clebsch--Gordan coefficients.
Taking $q_{m_J}$ to denote the population in the $\abs{m_J}$ sublevel(s) of $\tripptwo$, the full set of rate equations used for the Raman scattering fit are
\begin{align}
    \begin{split}
        \dot{p}_0 &= \Gamma_{01} p_1 + \Gamma_{02} (a_0 q_0 + a_1 q_1) \\
        \dot{p}_1 &= - \left( \Gamma_{01} + \Gamma_{21} \right) p_1 + \Gamma_{12} (a_0 q_0 + a_1 q_1) \\
        \dot{q}_0 &= - \left[ a_0 \left( \Gamma_{02} + \Gamma_{12} \right) + \frac{4}{3} \Gamma_t \right] q_0 + \frac{1}{6}\Gamma_t q_1 + 0.4 \Gamma_{21} p_1 \\
        \dot{q}_1 &= - \left[ a_1 \left( \Gamma_{02} + \Gamma_{12} \right) + \frac{7}{6} \Gamma_t \right] q_1 + \frac{4}{3}\Gamma_t q_0 + 0.6 \Gamma_{21} p_1 \\
        \dot{q}_2 &= \Gamma_t q_1.
    \end{split}
    \label{eq:rateeqs_fit}
\end{align}
Here $a_0 = 20/17$, $a_1 = 15/17$ and $\Gamma_t$ is an additional rate accounting for any scattering between sublevels of the $\tripptwo$ manifold.
We take the polarization angle of the \SI{679}{\nano\meter} pumping beam relative to the quantization axis $\theta_0$ as a fit parameter to describe the initial $m_J$-level occupation distribution $(0.4 \cos^2\theta_0 + 0.1 \sin^2 \theta_0, 0.6\cos^2\theta_0 + 0.3 \sin^2\theta_0, 0.6 \sin^2 \theta_0)$ of the $\tripptwo$-preparation protocol.
Additionally, we include a non-unity detection fidelity of the $\tripptwo$-manifold $\eta_{\rm{det}}$ as a fit parameter.
We note that Eqs.~\eqref{eq:rateeqs_fit} are only used for fitting the Raman scattering data shown in Fig.~\ref{fig:2}(a); for other situations in which the Raman scattering matters, such as in fits of the spin-lock and RB decay, we use the simpler model given in Eqs.~\eqref{eq:rateeqs}.

As described in the main text, the overall fit using Eqs.~\eqref{eq:rateeqs_fit} yields $\Gamma_{01} = \gammazo$, $\Gamma_{21} = \gammato$, $\Gamma_{02} = \gammazt$, $\Gamma_{12} = \gammaot$ at an effective lattice depth of $\ramandepth$; we also find $\Gamma_t = \gammatransfer$, $\eta_{\rm{det}}=\etatripptwo$ and $\theta_0 = \pumpingangle$.
For reference, when instead fitting only the $\trippzero$-preparation data to Eqs.~\eqref{eq:rateeqs}, we find $\Gamma_{01} = \gammazotpz$, $\Gamma_{21} = \gammatotpz$, $\Gamma_{02} = \gammazttpz$, $\Gamma_{12} = \gammaottpz$; when fitting the combined $\trippzero$ and $\tripptwo$-preparation data solely to Eqs.~\eqref{eq:rateeqs} without accounting for the pumping beam polarization, we instead obtain $\Gamma_{01} = \gammazoold$, $\Gamma_{21} = \gammatoold$, $\Gamma_{02} = \gammaztold$, $\Gamma_{12} = \gammaotold$.

Finally, we note that the effective depth reported here accounts for the zero-point motion of atoms cooled to the motional ground state.
We ignore the effect of nonzero temperature on reducing the depth which is small given our sideband cooling performance.
The depth at which these Raman scattering measurements were performed is roughly 6\% higher than the largest depth used for RB, for example as used in Fig.~\ref{fig:1}(f).

\section{Leakage from Raman scattering and RB fitting}

Importantly, Raman scattering leads to leakage of population out of the computational subspace.
This has implications for both modeling the error per Clifford and properly fitting the experimental RB data.
A careful treatment of the impact of leakage on RB can be found in Ref.~\cite{wood2018quantification}, which we follow here.
We begin by considering the fitting form to introduce the idea of leakage.
The standard RB form for a sequence of depth $m$ is 
\begin{align}
    p_1(m) = \frac{1}{2} + \frac{1}{2} (1-d_{\rm{SPAM}}) (2 \mathcal{F} - 1)^m.
    \label{eq:rbstandard}
\end{align}
The two fit parameters are $d_{\rm{SPAM}}$, which accounts for SPAM errors, and $\mathcal{F}$, which is the gate fidelity of interest.
We now consider the case of a leakage rate $L$ out of the computational subspace into a ``leakage'' space, as well as a seepage rate $S$ from the leakage space back into the computational space~\cite{wood2018quantification}.
In this case, the RB decay can be modeled as
\begin{align}
    p_1(m) = \frac{1}{2} \left( A + B \lambda^m \right)  + \frac{1}{2} (1 - d_{\rm{SPAM}}) (2 \mathcal{F}-1+L)^m.
    \label{eq:rbleakage}
\end{align}
Here $L = (1-A)(1-\lambda)$, $S = A(1-\lambda)$ and $A+B=1$.

For our simple fully dissipative model of Raman scattering, all relevant quantities can be derived from the fitted scattering rates.
Within a random Clifford sequence, we have on average the condition $p_0 = p_1 = (1-p_2)/2$.
For Clifford gate duration $T$, the dark $\tripptwo$ population should then evolve on average as $p_2(m) =  p_2^{\rm{ss}} (1 - e^{-m \Gamma^{\rm{ss}} T})$.
$p_2^{\rm{ss}}$ represents the steady-state population of $\tripptwo$ which is reached at a rate $\Gamma^{\rm{ss}}$.
These are given by
\begin{align}
    p_2^{\rm{ss}} &= \frac{\Gamma_{21}}{2 (\Gamma_{02} + \Gamma_{12}) + \Gamma_{21}},\\
    \Gamma^{\rm{ss}} &= \Gamma_{02} + \Gamma_{12} + \frac{\Gamma_{21}}{2}.
\end{align}
From the fitted rates, we find $p_2^{\rm{ss}} \approx \pss$ and $\Gamma^{\rm{ss}} = \gammass$ at a total effective lattice depth of $\ramandepth$.
Note that these quantities are also relevant for any case with continuous resonant driving, which will be the case for our characterization of the laser noise.
The background is expected to decay as $(1-p_2)/2$, and from this we see that
\begin{align}
    A = 1 - p_2^{\rm{ss}}, \qquad B = p_2^{\rm{ss}}, \qquad \lambda = e^{-\Gamma^{\rm{ss}} T}.
\end{align}
Alternatively, the leakage and seepage rates are given by
\begin{align}
    L = p_2^{\rm{ss}} (1 - e^{-\Gamma^{\rm{ss}} T}), \qquad S = (1-p_2^{\rm{ss}}) (1 - e^{-\Gamma^{\rm{ss}} T}).
\end{align}

Note that the Raman scattering measurements were performed at a higher in-plane lattice depth than what was used for all of the RB data.
For all error modeling and fitting, we scale all rates by a reduction factor to account for the lower lattice depth used for that experiment.
We additionally point out that for our best gate fidelities, the difference in extracted fidelity between the leakage RB fit form and the standard form is essentially negligible as the total decay over the measured range of Clifford depths is small.
The discrepancy is a small fractional difference across all parameters we measured, though on an absolute scale it is much larger for the lower-Rabi-frequency data, which sample more of the leakage.

\begin{figure}
    \centering
    \includegraphics{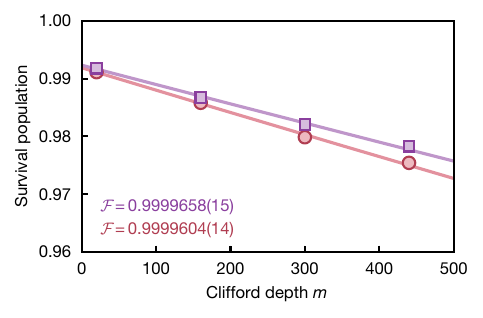}
    \caption{\textbf{Comparing RB with and without ionizing $\tripptwo$ before clock-state detection.}
    The red circles (purple squares) show RB measurements taken with (without) the $\tripptwo$ UV ionization pulse before imaging.
    That is, the plotted population is $p_1$ ($p_1+\eta_{\rm det}p_2$).
    The solid lines show fits to the standard RB form without leakage, with the extracted gate fidelities $\mathcal{F}$ displayed in the bottom left corner.}
    \label{fig:woion}
\end{figure}

An experimentally relevant implication of the leakage is that proper state detection is required in order to not overestimate the gate fidelity.
In particular, as mentioned in the State Preparation and Detection section, population left in the leakage space $\tripptwo$ is detected by our imaging scheme.
Thus, we apply ionization to remove $\tripptwo$ prior to imaging.
By comparing the RB fidelities with and without performing this ionization step, to lowest order we can estimate the leakage rate $L$.
This comparison is shown in Fig.~\ref{fig:woion}.
We observe an increase in inferred fidelity by $\noionize$, which is consistent with the predicted leakage rate $L=\leakageraman$ after accounting for the imperfect $\tripptwo$ detection efficiency $\eta_{\rm{det}}=\etatripptwo$ (see the Raman Scattering Characterization section).
Note that the data with ionization shown here are identical to the data in Fig.~\ref{fig:1}(f); however, we perform both of the fits here with the standard RB form Eq.~\eqref{eq:rbstandard} as opposed to the leakage RB form Eq.~\eqref{eq:rbleakage}.

\section{Frequency noise characterization}

As with RB, the spin-lock measurements for deducing the frequency noise are impacted by the decay in background signal caused by Raman scattering leakage.
Raman scattering causes decay of the signal even in the absence of laser noise, essentially setting a noise floor for the measurement.
For the resonant spin-lock data, we fit the data to the form $(1-p_2^{\rm{ss}}(1-e^{-\Gamma^{\rm{ss}} t}))/2 + A e^{-(\Gamma_{\rm{sl}} + (\Gamma_{01} + \Gamma_{21})/2) t}/2$ where only $A$ and $\Gamma_{\rm{sl}}$ are fit parameters, with $\Gamma_{\rm{sl}} = \pi^2 S_{\nu}(\Omega/2\pi)$.
For the detuned spin-lock data, we fit using a modified version of the rate equations in Eq.~\eqref{eq:rateeqs}, with an additional term $\mp \Gamma_{\rm{dsl}} (p_0 - p_1)/2$ added to the $\dot{p}_{0,1}$ equations to model incoherent exchange driven by the laser noise.
Here $\Gamma_{\rm{dsl}} = (\Omega/\tilde{\Omega})^2 \pi^2 S_{\nu}(\tilde{\Omega}/2\pi)$ with $\tilde{\Omega} = \sqrt{\Omega^2 + \Delta^2}$.

\section{Trap frequency and temperature characterization}

All measured values of the trap frequency $\omega_t$ and motional occupation $\bar{n}$ are obtained using sideband spectroscopy/thermometry, similar to what is shown in Fig.~\ref{fig:3}(b).
Note that for most of the data, such as in Fig.~\ref{fig:3}(e) and (f), we only measure the single dominantly coupled sideband of interest, in contrast to what is shown in Fig.~\ref{fig:3}(b).
This may lead to some systematic bias due to residual overlap between the sideband lineshapes, but we expect that this is a negligible effect for the parameters used.
For cases in which we solely infer $\omega_t$, we perform a simple fit of the blue sideband to a peak function and compute the difference from the position of the independently measured carrier transition.

The procedure to infer $\bar{n}$ with sideband thermometry is a bit more involved.
As a reminder of the sideband thermometry technique~\cite{diedrich1989laser, monroe1995resolved, leibfried2003quantum}, we assume a thermal distribution of harmonic oscillator states described by the distribution $P(n) = \bar{n}^n/(\bar{n}+1)^{n+1}$.
In the resolved-sideband limit, driving on the red ($\Delta = -\omega_t$) and blue ($\Delta = \omega_t$) sidebands leads to clock-state population dynamics which satisfy the relation
\begin{align}
    \frac{p_1^{\rm{rsb}}}{p_1^{\rm{bsb}}} = \frac{\bar{n}}{\bar{n}+1}.
\end{align}
Under the assumption of a thermal distribution, this relation holds for arbitrary probe durations, so long as there are no substantial heating or cooling dynamics.

Practically, we perform scans of the detuning across the first-order red and blue sideband transitions, fitting the resulting spectrum to a pair of normalized peak functions.
The duration of the probe pulse $t_{\rm{sb}}$ is taken to be close to a $\pi$-pulse time for the first-order sideband, which is still orders of magnitude smaller than the timescale for Raman scattering, in order to maximize the signal.
There is a non-negligible contribution of the carrier transition at the sideband [see Fig.~\ref{fig:3}(b), gray line] given the small $\bar{n} \ll 1$ we seek to characterize.
In order to account for this, we fit the sideband spectra to the form
\begin{align}
\begin{split}
    p_1(\Delta) &= A^{\rm{bsb}} \left[ g(\Delta; \omega_t, w) + \frac{\bar{n}}{\bar{n}+1} g(\Delta; -\omega_t,  w) \right] \\ &\qquad \qquad \qquad+ \frac{\Omega^2}{\tilde{\Omega}^2} \sin^2 \left( \frac{\tilde{\Omega} t_{\rm{sb}}}{2}\right).
\end{split}
\end{align}
The free parameters are the blue sideband peak amplitude $A^{\rm{bsb}}$, the motional occupation $\bar{n}$, a single shared width parameter $w$ and the trap frequency $\omega_t$. 
The carrier Rabi frequency $\Omega$ and detuning zero are fixed by independent measurements, and we take the carrier to have unity amplitude to good approximation; $\tilde{\Omega} = \sqrt{\Omega^2 + \Delta^2}$ is the generalized Rabi frequency.
$g(\Delta; \Delta_0, w)$ is a unity-normalized [$g(\Delta_0; \Delta_0,w)=1$] peak function centered at $\Delta_0$ and characterized by width $w$.
For the data in Fig.~\ref{fig:3}(b), we simultaneously fit the sidebands in both in-plane directions, effectively adding an additional pair of peak functions to the above fit form.

In a decoherence-free case, $g$ would be given by a sinc lineshape expected for coherent two-level dynamics; indeed, for sideband spectroscopy at lower trap frequencies, we observe relatively clean sinc lineshapes on the blue sideband.
However, for all thermometry data which are taken at higher trap frequencies, we instead empirically use a Lorentzian function $g(\Delta; \Delta_0, w) = 1/(1+((\Delta-\Delta_0)/w)^2)$ [see Fig.~\ref{fig:3}(b)].
The broadening is likely due to a combination of both spatial [see Fig.~\ref{fig:3}(d)] and temporal variations in the trap frequency.
We find that fitting the data in Fig.~\ref{fig:3}(b) with either Gaussian or sinc lineshapes yields similar but slightly smaller values $\bar{n} = 0.0064(2)$ [$0.0145(10)$] for the more [less] tightly confining direction; however, the fitted lineshapes exhibit substantially more systematic deviation from the data compared to the Lorentzian case.

The carrier beating measurements in Fig.~\ref{fig:3}(c) serve as an independent check of the temperatures extracted from sideband thermometry.
These dynamics can be understood very simply in the limit of $\bar{n} \ll 1$ where there is significant occupation only in $n=0$ and $n=1$.
In this case, $P(0) = 1/(\bar{n}+1) \approx 1 - \bar{n}$ and $P(1) \approx \bar{n}$.
For $\pi$-pulses calibrated to the $n=0$ carrier transition, the clock-state probability $p_1$ after an odd number $M$ of $\pi$-pulses is straightforwardly shown to be
\begin{align}
\begin{split}
    p_1(M) &= 1 - P(1) \sin^2 \left( \frac{\pi}{2} \eta^2 M \right) \\ &\approx 1 - \bar{n} \sin^2 \left( \frac{\pi}{2} \eta^2 M \right).
\end{split}
\end{align}
We see that in this $\bar{n} \ll 1$ regime, the frequency of the beat envelope is solely determined by the Lamb--Dicke parameter $\eta$ and the amplitude of the envelope is given by $\bar{n}$.
For the comparison line shown in Fig.~\ref{fig:3}(c), we compute the exact beating dynamics assuming a full thermal distribution without truncation and using independently calibrated $\bar{n}$ and $\eta$; we fit an additional Gaussian decay envelope to account for other dephasing effects.

\section{Derivation of error per Clifford}

\label{sec:error_modeling}

\subsection{Raman scattering}

To obtain the average gate error contribution from Raman scattering, we consider the depolarization of the Bloch vector due to the scattering processes $\Gamma_{01}$ and $\Gamma_{21}$ of $\ket{1}$.
The components of the Bloch vector in the equatorial plane decay as $(\Gamma_{01} + \Gamma_{21})/2$, half the total rate out of $\ket{1}$.
The $z$-component instead decays as $\Gamma_{01} + \Gamma_{21}/2$.
The average depolarization rate is then $2\Gamma_{01}/3 + \Gamma_{21}/2$, and thus the average Clifford error due to Raman scattering is given by 
\begin{align}
    r_{\rm{RS}} = \frac{1 - e^{-(2\Gamma_{01}/3 + \Gamma_{21}/2)T} + L}{2}.
\end{align}

\subsection{Frequency noise}

To model the frequency noise error, here we discuss and expand on a filter function approach to characterizing the sensitivity of the RB sequence to time-dependent noise at varying frequencies.
We begin with an overview of the approach, which follows Ref.~\cite{green2013arbitrary}.
We assume a time-dependent Hamiltonian of the form
\begin{align}
    H(t) = H_c(t) + H_0(t),
\end{align}
where $H_c(t)$ is the ideal control Hamiltonian and $H_0(t)$ is the noise Hamiltonian.
The solution to the time-dependent Schr\"odinger equation can be written as $U(t) = U_c(t) \tilde{U}(t)$, where $U_c(t)$ is the time-evolution operator associated with $H_c(t)$.
$\tilde{U}(t)$ obeys the following time-dependent Schr\"odinger equation in the transformed frame
\begin{align}
    i  \dot{\tilde{U}}(t) = \tilde{H}_0(t) \tilde{U}(t),
\end{align}
where $\tilde{H}_0(t) = U_c^{\dagger}(t) H_0(t) U_c(t)$.
The solution $\tilde{U}(t)$ can be expressed in terms of a Magnus expansion $\tilde{U}(t) = e^{-i \Phi(t)}$ with $\Phi(t) = \sum_{\mu=1}^{\infty} \Phi_{\mu}(t)$.
We restrict ourselves to the lowest order term which is given simply by
\begin{align}
    \Phi_1(t) = \int_0^{t} \dd \tau \tilde{H}_0(\tau).
\end{align}
 
We are interested in two-level systems where the original noise Hamiltonian is given by
\begin{align}
    H_0(t) = \pi \zeta(t)\, w(t) \vb{u} \cdot \bm{\sigma},
    \label{eq:H0}
\end{align}
where $\bm{\sigma}$ is a 3D vector of the Pauli matrices and $\vb{u}$ is a unit vector describing the direction in which the noise acts.
$\zeta(t)$ is some time-dependent stochastic noise amplitude described by a power spectral density $S_{\zeta}$.
The deterministic window $w(t)\in\{0,1\}$ accounts for noise that is only present while the laser is on; for noise that is always present, $w(t)=1$ at all times $t$.
In the transformed frame, we then simply have
\begin{align}
    \tilde{H}_0(t) = \pi \zeta(t) \tilde{\vb{u}}(t) \cdot \bm{\sigma}, \qquad \tilde{\vb{u}}(t) = w(t) \sum_{j = x,y,z} u_j \vb{e}_j(t)
\end{align}
where $\vb{e}_j(t)$ are the transformed lab-frame basis vectors, defined by the relation $U_c^\dagger(t) \sigma_j U_c(t) = \vb{e}_j(t) \cdot \bm{\sigma}$.
$\tilde{\vb{u}}(t)$ is then simply the instantaneous direction of the noise Hamiltonian in the toggling frame, which we introduce for notational convenience.
Expressing $\Phi = \bm{\phi} \cdot \bm{\sigma}$ with $\bm{\phi} = \sum_{\mu=1}^{\infty} \bm{\phi}_{\mu}$, the lowest-order Magnus expansion term is
\begin{align}
    \bm{\phi}_1(t) = \pi \int_0^t \dd t' \zeta(t') \tilde{\vb{u}}(t').
\end{align}
Computing the average power, we have
\begin{align}
    \langle \phi_{1,j}^2 \rangle = \pi^2 \int_0^{\infty} \dd f S_{\zeta}(f) F_j(f),
\end{align}
with $S_{\zeta}$ the single-sided PSD of $\zeta(t)$ and $F_j(f)$ the filter function
\begin{align}
    F_j(f) = \abs{\int_0^{T_m} \dd t\, \tilde{u}_j(t)\, e^{-i 2 \pi f t}}^2
    \label{eq:filtfunc}
\end{align}
Here $T_m$ is the total time to implement the RB sequence of Clifford depth $m$.
We will also make use of the total filter function
\begin{align}
    F(f) = \sum_j F_j(f) = \abs{\int_0^{T_m} \dd t\, \tilde{\vb{u}}(t)\, e^{-i 2 \pi f t}}^2.
    \label{eq:filtfunctotal}
\end{align}
 
For RB, we measure the surviving clock-state probability after a random Clifford circuit of depth $m$ with a recovery operation
\begin{align}
    p_1(m) = \overline{\abs{\bra{1} U(T_m) \ket{0}}^2} = \overline{|\bra{0} \tilde{U}(T_m) \ket{0}|^2}.
\end{align}
The overline denotes averaging over random Clifford sequences. 
Here we used the fact that in our implementation, the ideal evolution $U_c(T_m)$ implements a $\pi$-pulse.
Using the general expression $\tilde{U} = \cos(\phi) - i \sin(\phi) \bm{\phi} \cdot \bm{\sigma}/\phi$ with $\phi = \abs{\bm{\phi}}$, we find
\begin{align}
    p_1(m) = 1 - \overline{ \left\langle \sin^2(\phi) \frac{\phi_x^2 + \phi_y^2}{\phi^2}  \right\rangle} \approx 1 - \overline{\langle \phi_x^2 + \phi_y^2 \rangle}.
    \label{eq:p1}
\end{align}
The latter expression is valid for $\phi \ll 1$.
We see that the result only depends on the filter functions $F_j(f)$ in the equatorial plane; it is worth noting that for RB the average filter functions $\overline{F_j(f)}$ are approximately identical in all three directions, up to small contributions at the boundary of the sequence due to the requirement that we start and end in the $z$-basis.

Using the above, we can extract the fidelity $\mathcal{F}$ by numerically computing the filter functions $F_j(f)$ for various depths $m$, integrating with the PSD to obtain a decay curve $p_1(m)$ and then fitting the slope of the decay.
However, we now show that the average error per gate can be obtained to good approximation analytically.
For this, we will explicitly use our virtual-$Z$ Clifford compilation.
The RB sequence is composed of blocks of $X(\pi/2)$ pulses executed over a time $t_p=\pi/(2\Omega)$, with an idle time $t_w$ between.
That is, the $k$th block is executed between times $t_k$ and $t_{k+1}$ for $t_k = kT$  with $T=t_p+t_w$ for $k=0,1,\hdots$.
More specifically, the $\pi/2$-pulse is executed between $t_k$ and $t_k + t_p$, and the idle between $t_k+t_p$ and $t_{k+1}$.
Instantaneous $Z$-rotations are executed between blocks at $t_k$.

For the rest of this section, we will focus on the specific case of frequency noise.
In this case, we have $\vb{u} = (0, 0, 1)$ and $w(t) = 1$ at all times.
That is, the noise Hamiltonian is given by
\begin{align}
    H_0^{\rm{(FN)}}(t) = \pi \delta(t) \sigma_z.
\end{align}
Here $\delta(t) = \nu(t) - \nu_0$ is the stochastically fluctuating atom-laser detuning which is well described by the laser frequency noise PSD $S_{\nu}(f)$.
To compute the filter function, we need to then track the dynamics of $\vb{e}_z$.
Each $X(\pi/2)$ pulse simply rotates $\vb{e}_z \to \vb{e}_y$ and $\vb{e}_y \to -\vb{e}_z$ over time $t_p$ while leaving $\vb{e}_x$ unchanged.
Virtual-$Z$ $\pi/2$-rotations instead leave $\vb{e}_z$ unchanged while mapping $\vb{e}_y \to \vb{e}_x$ and $\vb{e}_x \to -\vb{e}_y$, but do so instantaneously at the boundary times $t_k$.
We will define $\vb{b}_k \equiv \vb{e}_z(t_k)$ and $\vb{c}_k \equiv \vb{e}_x(t_k)$ evaluated after any virtual $Z$-rotations at the boundary between the $(k-1)$th and $k$th blocks.
During the $k$th $\pi/2$-pulse, we have $\tilde{\vb{u}}(t) = \vb{b}_k \cos(\Omega(t-t_k)) + \vb{b}_{k+1} \sin(\Omega(t-t_k))$ and during the idle, we have $\tilde{\vb{u}}(t) = \vb{b}_{k+1}$.
We then find that we can write
\begin{align}
    \tilde{\vb{u}}(t) = \sum_k \vb{b}_k \Lambda^{\rm{(FN)}}(t-t_k),
\end{align}
where $\Lambda^{\rm{(FN)}}(t)$ describes a half sinusoidal oscillation over $2t_p$ with a hold of $t_w$ at the maximum, and is $0$ outside of this range.
We thus find that the total filter function is given by
\begin{align}
    F^{\rm{(FN)}}(f) = \abs{\mathcal{L}^{\rm{(FN)}}(f)}^2 \abs{ \sum_k \vb{b}_k e^{-i 2 \pi f k T}}^2.
    \label{eq:Ftotal_FN}
\end{align}
Here $\mathcal{L}^{\rm{(FN)}}(f)$ is the Fourier transform of $\Lambda^{\rm{(FN)}}(t)$.

The first factor in Eq.~\eqref{eq:Ftotal_FN} is a per-pulse form factor $\mathcal{L}^{\rm{(FN)}}(f)$.
This factor is relatively straightforward to evaluate.
$\Lambda^{\rm{(FN)}}(t)$ can be symmetrized around $t=0$ such that $\Lambda^{\rm{(FN)}}(t) = \sin(\Omega (t_p+t_w/2-\abs{t}))$ for $t_w/2 < \abs{t} < t_p + t_w/2$, $\Lambda^{\rm{(FN)}}(t) = 1$ for $\abs{t} < t_w/2$ and $\Lambda^{\rm{(FN)}}(t) = 0$ otherwise.
The Fourier transform is then given by
\begin{align}
\begin{split}
    \abs{\mathcal{L}^{\rm{(FN)}}(f)}&^2 = \left(\frac{2}{\Omega^2 - \omega^2} \right)^2 \times \\ &\left[ \Omega \cos\left(\omega (t_p + t_w/2) \right) +  \frac{\Omega^2}{\omega} \sin(\omega t_w/2)  \right]^2 
\end{split}
\end{align}

The second term in Eq.~\eqref{eq:Ftotal_FN} is a structure factor describing correlations across the RB sequence.
Let us denote $g_b(d) = \overline{\vb{b}_k \cdot \vb{b}_{k+d}}$.
Here we will begin by computing $\mathcal{B}(f) = \sum_{d=-\infty}^{\infty} g_b(d) e^{i d \omega T} = 1 + 2\sum_{d=1}^{\infty} g_b(d) \cos(d \omega T)$, where we introduce $\omega = 2 \pi f$.
We can notice that $\vb{b}_{k+1} = \vb{e}_y(t_k)$ as virtual-$Z$ rotations do not affect $\vb{e}_z(t)$; thus $g_b(1) = 0$, and in fact $g_b(d) = 0$ for all odd $d$ due to this deterministic $\pi/2$ rotation.
Taking a net $Z(\varphi_k)$ rotation to be applied at the edge between pulse $k$ and $k+1$, we have $\vb{b}_{k+2} = - \vb{b}_k \cos(\varphi_k) + \vb{c}_k \sin(\varphi_k)$.
If we change from one Clifford to another between pulses $k$ and $k+1$, then the $\varphi_k$ are randomly chosen from $\lbrace 0, \pm \pi/2, \pi \rbrace$ such that $\overline{\cos \varphi_k} = \overline{\sin{\varphi_k}} = 0$.
The only case in which this does not hold is when we perform one of the 4 Cliffords which require a pair of $\pi/2$-pulses to be performed successively, such that deterministically we have $\varphi_k = 0$.
For any given pulse, there is a 2/3 chance that the pulse is one of the 16 single-pulse Cliffords, and a 1/6 chance each that the pulse is either the first or second $\pi/2$-pulse of one of the 4 two-pulse Cliffords.
Thus we get $g_b(2) = -1/6$.
Further, any successive chain of $l$ two-pulse Cliffords without any single-pulse Cliffords in between will yield correlation as the virtual-$Z$ rotation between them does not affect $\vb{b}_{k+2l}$.
Since there are 4 two-pulse Cliffords out of the 20 Cliffords which have at least one pulse, there is a 1/5 probability to apply each successive two-pulse Clifford.
Thus we have $g_b(2l) = (-1)^l 1/6 (1/5)^{l-1}$ for $l \geq 1$.
Performing the geometric sum, we find
\begin{align}
    \mathcal{B}(f) = \frac{73+5 \cos(2 \omega T)}{6(13 + 5 \cos(2 \omega T))}.
    \label{eq:structureB}
\end{align}

Up to boundary effects which we will ignore, the structure factor in Eq.~\eqref{eq:Ftotal_FN} will scale with the number of $\pi/2$-pulses.
Taking the average filter function over RB sequences of depth $m$, we have $\overline{F^{\rm{(FN)}}(f)} \approx m F_C^{\rm{(FN)}}(f)$ where $F_C$ is a per-pulse filter function, which in our case coincides with a per-Clifford filter function since there is one pulse on average per Clifford in our compilation; for other compilations, there may be a non-unity numerical factor scaling the per-pulse filter to a per-Clifford filter.
The per-Clifford filter function here is given simply by
\begin{align}
    F_C^{\rm{(FN)}}(f) = \mathcal{B}(f) \abs{\mathcal{L}^{\rm{(FN)}}(f)}^2.
\end{align}
We can finally evaluate the gate error contribution from the frequency noise PSD $S_{\nu}(f)$, using $\langle \phi_x^2 + \phi_y^2 \rangle \approx m r_{\rm{FN}}$ in Eq.~\eqref{eq:p1}, to be
\begin{align}
    r_{\rm{FN}} \approx \frac{2}{3} \pi^2 \int_0^{\infty} \dd f S_{\nu}(f) F_C^{\rm{(FN)}}(f).
    \label{eq:rfn}
\end{align}

\begin{figure}
    \centering
    \includegraphics{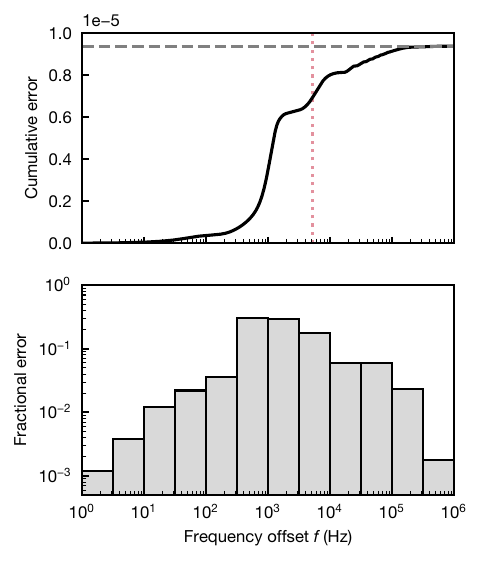}
    \caption{\textbf{Relative contribution of different frequency noise bands to gate error.}
    (top)~Cumulative frequency-noise error $r_{\rm{FN}}(f) = \frac{2}{3}\pi^2\int_0^f \dd f' S_{\nu}(f') F_C^{\rm{(FN)}}(f')$.
    The red dotted line indicates where $f$ is equal to the Rabi frequency $\Omega/2\pi = \SI{5.12}{\kilo\hertz}$.
    The gray dashed line indicates the total error $r_{\rm{FN}} = r_{\rm{FN}}(\infty) = \errorfreq$.
    In practice, we take $\infty$ to be achieved at $f = \SI{1}{\mega\hertz}$.
    (bottom)~Fractional contribution of different frequency bands to the total error $r_{\rm{FN}}(f_l,f_h)/r_{\rm{FN}}$, with $r_{\rm{FN}}(f_l,f_h) =\frac{2}{3}\pi^2\int_{f_l}^{f_h} \dd f S_{\nu}(f) F_C^{\rm{(FN)}}(f)$.
    Each bar indicates a half-decade range.
    }
    \label{fig:rfn_breakdown}
\end{figure}

We briefly point out some key features of the derived filter function $F_C^{\rm{(FN)}}(f)$.
We will assume no idle time $t_w=0$ for these considerations.
At low frequencies $\omega \ll \Omega$, the filter function reaches a plateau which scales as $1/\Omega^2$.
At high frequencies $\omega \gg \Omega$, the filter function decays rapidly as $1/\omega^4$.
Thus for white frequency noise $S_{\nu}(f) = \mathrm{const}$, the error $r_{\rm{FN}}$ scales as $1/\Omega$.
The filter function for $t_w=0$ is universal upon a scaling of the frequency axis by $t_p = \pi/(2\Omega)$ and the amplitude by $t_p^2$.

One of the key advantages of the filter function approach is that it provides direct insight into which bands of the noise PSD contribute most significantly to the error.
In Fig.~\ref{fig:rfn_breakdown}, we show the error breakdown for the gate parameters used in Fig.~\ref{fig:1}(f).
We find that there are substantial contributions to the total error over three orders of magnitude in frequency space, from $\SI{100}{\hertz}$ to $\SI{100}{\kilo\hertz}$.
For $f < \SI{100}{\hertz}$, the error contribution is only a few percent, supporting our finding in Fig.~\ref{fig:4} that high-fidelity gate performance can be achieved without referencing the laser to an ultrastable Si cavity.

\subsection{Intensity noise}

Here we take a brief detour to discuss the effect of laser intensity noise on the fidelity.
The effect of intensity fluctuations can be determined straightforwardly from the previously discussed filter function formalism.
In contrast to the frequency noise case, intensity noise acts at an angle relative to the primary axes due to the probe intensity shift, with the exact angle depending on the ratio of the Rabi frequency to the probe shift.
Importantly, the intensity noise error tends to grow with Rabi frequency, as will be discussed below, making it one of several limitations to achieving high-fidelity gate performance at shorter gate times.

The standard PSD for characterizing laser intensity noise is the relative intensity noise (RIN).
The RIN is the PSD of $\epsilon(t) = (I(t)-I_0)/I_0$, where $I(t)$ is the stochastically varying laser intensity and $I_0$ is the time-averaged intensity.
In this case, the noise Hamiltonian is
\begin{align}
    H_0^{\rm{(IN)}}(t) = \pi w(t) \epsilon(t) \frac{\Omega_I}{2\pi} \left( \sin \chi\, \sigma_x + \cos \chi\, \sigma_z \right).
\end{align}
Here $\Omega_I = \sqrt{(\Omega/2)^2 + (2\pi \delta_I)^2}$ and $\zeta(t) = \epsilon(t) \Omega_I/(2\pi)$.
$\chi$ is determined by the relation $\tan \chi = \Omega/(4 \pi \delta_I)$, and $\vb{u} = (\sin \chi, 0, \cos \chi)$.
There are a few key differences compared to our previous analysis of just the frequency noise.
First, we note that the intensity noise only acts when the laser is on, and thus $w(t) = 1$ only for $t_k < t < t_k + t_p$ and is 0 otherwise.
This corresponds to a slightly modified pulse form $\Lambda^{\rm{(IN)}}(t)$, specifically with $\Lambda^{\rm{(IN)}}(t) = 0$ for $\abs{t} < t_w/2$.
The second key change we need to make is to additionally keep track of $\vb{c}_k$.
It is clear that the $\pi/2$-pulses do not affect $\vb{e}_x(t)$.
Thus we can express the transformed noise vector as
\begin{align}
    \tilde{\vb{u}}(t) = \sum_k \left[ \cos \chi\, \vb{b}_k \Lambda^{\rm{(IN)}}(t-t_k) + \sin \chi\, \vb{c}_k \Pi^{\rm{(IN)}}(t-t_k) \right],
\end{align}
where $\Pi^{\rm{(IN)}}(t)$ is just a rectangular pulse of height $1$ for duration $t_p$.
Taking the square of the Fourier transform and averaging over random sequences, we find that we now need to evaluate the correlations $g_{bc}(d) = \overline{\vb{b}_k \cdot \vb{c}_{k+d}}$ and $g_c(d) = \overline{\vb{c}_k \cdot \vb{c}_{k+d}}$, as well as the form factor $\mathcal{P}^{\rm{(IN)}}(f)$ of $\Pi^{\rm{(IN)}}(t)$ (and the updated form factor $\mathcal{L}^{\rm{(IN)}}(f)$ of $\Lambda^{\rm{(IN)}}(t)$).

The form factor for the rectangular pulse is given simply by
\begin{align}
    \abs{\mathcal{P}^{\rm{(IN)}}(f)}^2 = \left[\frac{\sin(\omega t_p/2)}{\omega/2} \right]^2.
\end{align}
The slight modification of the pulse envelope leads to
\begin{align}
\begin{split}
    \abs{\mathcal{L}^{\rm{(IN)}}(f)}&^2 = \left(\frac{2}{\Omega^2 - \omega^2} \right)^2 \times \\ &\left[ \Omega \cos(\omega (t_p + t_w/2)) + \omega \sin(\omega t_w/2)  \right]^2.
\end{split}
\end{align}
For the correlations, we have the relation $\vb{c}_{k+1} = \vb{c}_k \cos \varphi_k + \vb{b}_k \sin \varphi_k$.
Again the only time we can get a correlation is when we have $k$ at the start of a two-pulse Clifford such that $\varphi_k = 0$ systematically.
From this we see $g_c(1) = 1/6$ and $g_{bc}(1) = 0$.
However, beyond that there must be at least one random virtual-$Z$ which randomizes $\vb{c}_{k+d}$ for $d \geq 2$, and thus $g_c(d\geq2) = 0$ and $g_{bc}(d\geq2) = 0$.
Further, by inspection we have $g_c(0) = 1$ and $g_{bc}(0) = 0$.
Because $g_{bc}(d)$ is identically zero, we do not get an additional structure factor from cross terms between the two noise directions.
The relevant new structure factor for the $x$-direction noise is given by
\begin{align}
    \mathcal{C}(f) = 1 + \frac{1}{3} \cos(\omega T).
\end{align}
From this we obtain for the per-Clifford filter function
\begin{align}
    F_C^{\rm{(IN)}}(f) = \cos^2 \chi\, \mathcal{B}(f) \abs{\mathcal{L}^{\rm{(IN)}}(f)}^2 + \sin^2 \chi\, \mathcal{C}(f) \abs{\mathcal{P}^{\rm{(IN)}}(f)}^2.
\end{align}
The average gate error from the laser RIN $S_{\epsilon}(f)$ is then
\begin{align}
    r_{\rm{IN}} \approx \frac{2}{3} \pi^2 \left( \frac{\Omega_{I}}{2\pi} \right)^2 \int_0^{\infty} \dd f S_{\epsilon}(f) F_C^{\rm{(IN)}}(f).
\end{align}
Based on the measured RIN in our system, we find $r_{\rm{IN}} \approx 0.03 \times 10^{-5}$ for data shown in Fig.~\ref{fig:1}(f).
At a fixed magnetic field and assuming a white-noise RIN spectrum, $r_{\rm{IN}} \sim \Omega$ for $\Omega \gg 2\pi \delta_I$ and $r_{\rm{IN}} \sim \Omega^3$ for $\Omega \ll 2\pi \delta_I$.
For our current RIN, we find $r_{\rm{IN}}$ exceeds $10^{-5}$ at $\Omega \approx 2 \pi \times \SI{30}{\kilo\hertz}$ and $10^{-4}$ at $\Omega \approx 2 \pi \times \SI{80}{\kilo\hertz}$ assuming $B = \SI{460}{G}$.
We note that over this Rabi frequency range, the frequency noise error $r_{\rm{FN}}$ also increases up to $\approx 2 \times 10^{-4}$ and the resolved sideband regime of excitation considered in this work breaks down.
Thus intensity noise is one of several challenges to achieving error rates $<10^{-4}$ with much shorter gate times and larger Rabi frequencies than explored in this work.

\subsection{Off-resonant sideband excitation}

We now move on to modeling the off-resonant sideband excitation error.
We find that this error mechanism can also be described in the same filter function formalism as for laser noise, and the exact error can be obtained by using the frequency noise $r_{\rm{FN}}$ formula with a specific noise PSD, as we will show now.
We consider the lowest-order, Lamb--Dicke Hamiltonian with a resonant drive
\begin{align}
    H(t) = \omega_t a^{\dagger} a + \frac{\Omega}{2} w(t) \left[ \sigma_x - \eta \sigma_y \left( a + a^{\dagger} \right) \right].
\end{align}
As a reminder, $w(t)$ describes the gating of the pulses in the same way as for the intensity noise case, with $w(t)=1$ during the $\pi/2$-pulses and 0 during the idle between pulses.
The sideband drive always operates at a $\pi/2$ angle with respect to the carrier drive.
We begin by going into the interaction frame of the harmonic oscillator $\omega_t a^{\dagger}a$ which gives
\begin{align}
    H(t) = \frac{\Omega}{2} w(t) \left[ \sigma_x - \eta \sigma_y \left( a e^{-i \omega_t t} + a^{\dagger} e^{i \omega_t t} \right) \right].
\end{align}
We take the carrier drive, along with virtual-$Z$ rotations which we have not explicitly written, as the control term.
Then the remaining sideband term serves as our time-dependent ``noise'' Hamiltonian.
Here $\zeta(t) = \eta \Omega q(t)/2\pi$ with $q(t) = a e^{-i \omega_t t} + a^{\dagger} e^{i \omega_t t}$.
The noise is aligned in the $y$-direction so $\vb{u} = (0, 1, 0)$.
During each pulse, $\vb{e}_y(t)$ is again a combination of $\vb{b}_k$ and $\vb{b}_{k+1}$, so the structure factor is again $\mathcal{B}(f)$ from Eq.~\eqref{eq:structureB}.
The form factor is modified slightly to be
\begin{align}
\begin{split}
    \abs{\mathcal{L}^{\rm{(SB)}}(f)}&^2 = \left( \frac{2}{\omega^2 - \Omega^2} \right)^2 \times \\ &\left[\omega \cos(\omega (t_p + t_w/2)) + \Omega \sin(\omega t_w/2) \right]^2.
    \end{split}
\end{align}
Again we have a per-Clifford filter function
\begin{align}
    F_C^{\rm{(SB)}}(f) = \mathcal{B}(f) \abs{\mathcal{L}^{\rm{(SB)}}(f)}^2.
\end{align}

A major difference in the calculation, however, is that our time-dependent noise now involves the operator $q(t)$.
We handle this in the following way.
We assume the initial state begins in the ground motional level $\ket{n=0}$.
Then in the transformed frame of the ideal control Hamiltonian, the amplitude to end in $\ket{n=1}$ after the RB sequence is given by the Kraus operator
\begin{align}
    K_1 = i \frac{\eta \Omega}{2}\, \vb{A} \cdot \vb*{\sigma}, \qquad \vb{A} = \int_0^{T_m} \dd t\, e^{i \omega_t t}\, \tilde{\vb{u}}(t).
\end{align}
As before, $\tilde{\vb{u}}(t)$ is the ``noise" direction in the transformed frame, including the gating function $w(t)$.
The amplitude to remain in $\ket{n=0}$ is given by another Kraus operator $K_0$.
We truncate at lowest order in $\eta$ and thus ignore excitation to higher levels $n\geq 2$.
Under this approximation, conservation of probability gives $K_0^{\dagger} K_0 + K_1^{\dagger} K_1 = 1$.
The average gate fidelity for the qubit can be expressed in terms of the Kraus operators as $\mathcal{F} = \frac{\sum_i \abs{\mathrm{Tr} K_i}^2 + 2}{6}$~\cite{horodecki1999general, nielsen2002simple}.
Since $K_1$ is composed of Pauli matrices, $\mathrm{Tr}K_1 = 0$.
From the normalization condition, we can write $K_0 \approx 1 - K_1^{\dagger} K_1/2 + i h$ for some Hermitian operator $h$ to lowest order in $\eta$.
From this we find $\abs{\mathrm{Tr} K_0}^2 = 4 - 2 \mathrm{Tr} \left( K_1^\dagger K_1 \right)$.
Thus, the sideband error of the total $m$-depth RB sequence is given by
\begin{align}
    r_{\rm{SB}}^{(m)} = \mathrm{Tr} \left( K_1^\dagger K_1 \right)/3.
\end{align}

Using the identity $(\vb{A}^* \cdot \vb*{\sigma})(\vb{A} \cdot \vb*{\sigma}) = \abs{\vb{A}}^2 + i (\vb{A}^* \times \vb{A}) \cdot \vb*{\sigma}$, we find $K_1^\dagger K_1 = \frac{\eta^2 \Omega^2}{4} \left[ \abs{\vb{A}}^2 + i (\vb{A}^* \times \vb{A}) \cdot \vb*{\sigma} \right]$.
Thus, we can compute the trace to be
\begin{align}
    \mathrm{Tr} \left( K_1^\dagger K_1 \right) = \frac{\eta^2 \Omega^2}{2} F \left( \frac{\omega_t}{2\pi} \right).
\end{align}
Here we used the fact that $\abs{\vb{A}}^2$ is just the total filter function $F$ defined in Eq.~\eqref{eq:filtfunctotal}, evaluated specifically at $f = \omega_t/2\pi$.
Averaging over RB sequences, we then get the per-Clifford error from sideband excitation
\begin{align}
    r_{\rm{SB}} = \frac{\eta^2 \Omega^2}{6} F_C^{\rm{(SB)}} \left( \frac{\omega_t}{ 2\pi } \right).
    \label{eq:rsb}
\end{align}
By properly accounting for the difference in $\mathcal{L}^{\rm{(FN)}}$ and $\mathcal{L}^{\rm{(SB)}}$, we see that this exact result is equivalent to Eq.~\eqref{eq:rfn} for the frequency noise error $r_{\rm{FN}}$ with the specific noise PSD
\begin{align}
    S_{\nu}^{\rm{(SB)}}(f) = \eta^2 \left( \frac{\omega_t}{2\pi} \right)^2 \delta \left( f - \frac{\omega_t}{2\pi} \right).
\end{align}
We emphasize that $S_{\nu}^{\rm{(SB)}}$ should be integrated with the frequency noise filter function $F_C^{\rm{(FN)}}$ in Eq.~\eqref{eq:rfn} as opposed to the sideband filter function $F_C^{\rm{(SB)}}$ in order to obtain the correct error in Eq.~\eqref{eq:rsb}.
We have found good agreement of this analytic result with direct numerical simulation of RB in the Lamb--Dicke Hamiltonian.

\subsection{Motional temperature averaging}

Here we derive the error contribution from thermal averaging over different carrier Rabi frequencies.
We note that these results are similar to what has been reported previously in trapped-ion contexts~\cite{ballance2016high}, though there are some slight differences due to the nature of the gates being considered.

We begin by deriving a formula for the average error in implementing a $\theta$-pulse due to coherent random fluctuations in the applied rotation angle $\Delta \theta$.
The average gate fidelity can be related to the entanglement fidelity $\mathcal{F}_e$ for a qubit as $\mathcal{F} = (2\mathcal{F}_e+1)/3$~\cite{horodecki1999general,bowdrey2002fidelity,nielsen2002simple}.
The target operation is a $\theta$-pulse about some axis $j$, given by $U = e^{-i \theta \sigma_j/2}$.
A coherent rotation error of $\Delta \theta$ relative to this can be described by a unitary channel $V = e^{- i \Delta \theta \sigma_j/2}$, yielding an entanglement fidelity $\mathcal{F}_e = \abs{\mathrm{Tr} V}^2/4 = \cos^2 (\Delta \theta/2)$~\cite{schumacher1996sending, pedersen2007fidelity}.
Plugging this in, we find the average error
\begin{align}
    r_{\Delta \theta} = \frac{2}{3} \sin^2 \frac{\Delta \theta}{2} \approx \frac{\theta^2}{6} \varepsilon^2.
\end{align}
In the last step we have defined the fractional error $\varepsilon = \Delta \theta/\theta$.
For a $\pi/2$-pulse, the prefactor would be $\pi^2/24$.
For our Clifford compilation, we have to average over four zero-pulse Cliffords, sixteen $\pi/2$-pulse Cliffords and four $\pi$-pulse Cliffords, from which we get an average prefactor $\overline{\theta^2}/6 = \pi^2/18$.

The thermal distribution leads to averaging over a spread of Rabi frequencies, of which we can compute the fractional variation $\varepsilon$.
For simplicity, we will work in the Lamb--Dicke approximation for the carrier Rabi frequencies
\begin{align}
    \Omega_{n,n} \approx \Omega_0 \left[1 - \eta^2( n + 1/2) \right].
\end{align}
Note that it is possible to proceed analytically without making this approximation, but we find this approximate result slightly more illuminating.
Since our pulse calibration approximately yields the $\pi/2$-pulse time for the $n=0$ carrier Rabi frequency, the relevant deviation is $\Omega_{n,n}-\Omega_{0,0} \approx -\Omega_0 \eta^2 n$.
Using $\langle n^2 \rangle = \bar{n}(2\bar{n} + 1)$, we then find
\begin{align}
    \varepsilon^2 = \frac{\langle \left( \Omega_{n,n}-\Omega_{0,0} \right)^2 \rangle}{\Omega_{0,0}^2} \approx \eta^4 \bar{n} (2\bar{n} + 1).
\end{align}
We thus find for our virtual-$Z$ compilation the error contribution from motional temperature to be
\begin{align}
    r_{\rm{TA}} \approx \frac{\pi^2}{18} \eta^4 \bar{n} (2 \bar{n} + 1).
\end{align}
We note that if the pulse time is calibrated for the mean Rabi frequency $\langle \Omega_{n,n} \rangle$ instead of $\Omega_{0,0}$, one obtains a similar result but with the last factor replaced by $\bar{n} + 1$.

We note that the formalism used here is most appropriate for pulse-to-pulse random fluctuations.
The temperature, however, is a quasi-static error which is fixed over a given instance of the RB sequence~\cite{ball2016effect}.
We find that the above formula agrees well with simulations when fitting the RB decay over short Clifford depths.
At longer depths, simulations show that the RB decay tends to slow down, yielding lower inferred errors using a single exponential fit.

\subsection{Quasi-static intensity and detuning variations}

Another source of gate error arises from quasi-static variations in laser intensity and frequency.
Relevant examples of this in our system include spatial inhomogeneity of the clock laser intensity over the qubit register as well as slow drift of the laser frequency, in particular when the Si lock is not engaged.
The effect of such errors can be treated using the zero-frequency limit of the filter function formalism introduced previously.
Averaging over a fractional intensity spread with rms deviation $\sigma_\epsilon$ about the calibrated point, we have the quasi-static intensity error given by
\begin{align}
    r_{\rm{QI}} = \frac{\Omega_I^2}{6} \sigma_\epsilon^2 F_C^{\rm{(IN)}}(0).
\end{align}
Based on the Rabi flopping data in Fig.~\ref{fig:1}(d), we estimate $\sigma_\epsilon \approx 7 \times 10^{-4}$ such that $r_{\rm{QI}} \approx 0.08 \times 10^{-5}$.
Similarly for averaging over detuning fluctuations with rms deviation $\sigma_\delta$ about the calibrated point, we have
\begin{align}
    r_{\rm{QF}} = \frac{2}{3}\pi^2 \sigma_{\delta}^2 F_C^{\rm{(FN)}}(0).
\end{align}
At $\Omega = 2\pi \times \SI{5}{\kilo\hertz}$, $r_{\rm{QF}}$ reaches $10^{-5}$ at $\sigma_\delta \approx \SI{22}{\hertz}$.

\begin{table}
    \centering
    \begin{tabular}{ccc}
        \toprule
         Error & Theoretical (10$^{-5}$) & Measured (10$^{-5}$) \\
         \midrule
         Raman scattering & 1.61 & \\
         Frequency noise & 0.94 & \\
         Sideband excitation & 0.02--1.35 & \\
         Thermal averaging & 0.35 & \\
         Intensity noise & 0.03 & \\
         Quasi-static intensity & 0.08 & \\
         \midrule
         Total & 3.03--4.36 & 3.94(14) \\
         \bottomrule
    \end{tabular}
    \caption{\textbf{Gate error budget.} 
    The theoretically calculated values assume $\Omega = \bestrbrabi$, $t_p = \pi/2\Omega$, $t_w = \SI{1.7}{\micro\second}$, $\bar{n} = 0.007$.
    For the thermal averaging effect, we assume $\omega_t = 2\pi \times \SI{154.9}{\kilo\hertz}$.
    The range of trap frequency values for the sideband excitation error corresponds to $\omega_t = 2\pi \times 153.7$--$\SI{156.1}{\kilo\hertz}$ (note that the lower error number corresponds to the upper end of the trap-frequency range), which reflects the observed time variation of the trap frequency.
    The experimentally measured number corresponds to the data shown in Fig.~\ref{fig:1}(f).
    }
    \label{tab:budget}
\end{table}

\section{Error budget}

In Table~\ref{tab:budget}, we present a summary of the various calculated error contributions to the gate fidelity in comparison to the measured results from Fig.~\ref{fig:1}(f).
All errors are computed using the derived results discussed above.
Because of the high sensitivity of the sideband excitation error to the exact trap frequency, in the error budget we report a range of sideband excitation error values corresponding to a trap frequency spread of $\omega_t = 2\pi \times 153.7$--\SI{156.1}{\kilo\hertz} which we observed over time on repeat measurements of the trap frequency at the lattice depth condition used for the data in Fig.~\ref{fig:1}(f).
The trap frequency $\omega_t = 2 \pi \times \SI{154.9}{\kilo\hertz}$ used for the thermal averaging error corresponds to the center of this range.

\section{Stability of gate fidelity}

\begin{figure}
    \centering
    \includegraphics{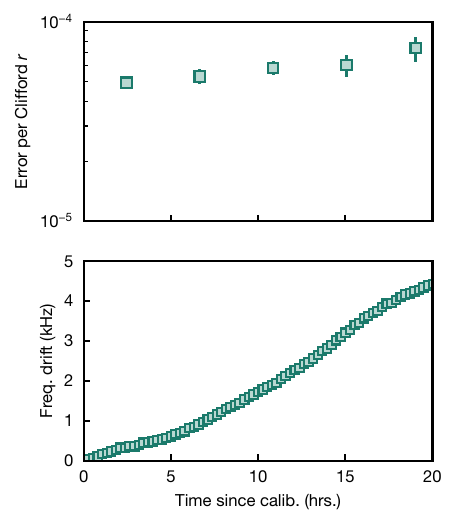}
    \caption{\textbf{Stability of single-qubit gate fidelity over time.}
    (top)~Measured error per Clifford over a 20-hour duration without any recalibration of the $\pi/2$-pulse duration.
    For these data, the lock to Si is not engaged and the laser frequency is recalibrated on the atoms roughly every 16~minutes.
    The time axis is with respect to the time of the last pulse-duration calibration.
    (bottom)~Measured laser frequency drift relative to the atoms over time during the RB measurement.}
    \label{fig:rbstability}
\end{figure}

For most of the RB data shown in this work with the Si lock engaged, we recalibrate the atom-laser detuning $\delta$, both with and without the probe shift $\delta_I$, as well as the $\pi/2$-pulse duration $t_p$ every 1.5--2~hours over the course of the data-taking.
Typical RB runs took around 4--5~hours to complete.
For the data shown in Fig.~\ref{fig:4} without the Si lock, we performed recalibrations of $\delta$ with the probe shift every 8 minutes, while maintaining the usual rate of $t_p$ recalibrations; for these data, we did not recalibrate $\delta$ without the probe shift during the run.

To further demonstrate the stability of our single-qubit gate performance, in Fig.~\ref{fig:rbstability} we show the error per Clifford over a 20-hour duration without any recalibration of $t_p$.
These data are taken without the Si lock, and we perform the $\delta$ recalibration with the probe shift roughly every 16~minutes; again we do not recalibrate $\delta$ without the probe shift for these experiments.
Unlike the rest of the RB data shown in this work, we did not enforce exactly 20 random sequences per depth in this case.
We find that we are able to maintain an error rate $<10^{-4}$ over this nearly day-long campaign while essentially only compensating for slow drift of the ULE cavity.
We do observe a small increase in error over time, which could be due to a combination of slow drift in $t_p$ as well as a varying ULE cavity drift rate.

For this dataset, the laser frequency drift was much more monotonic than that shown in Fig.~\ref{fig:4} as the ULE had been maintained in a steady-state lock for substantially longer beforehand.
The average linear drift over this measurement period was around $\SI{5.3}{\kilo\hertz/day}$.
However, the observed ULE drift remains nonlinear.
Possible causes include instability in circulating ULE power and deviations from the optimal zero-crossing temperature of the cavity spacer.
Nevertheless, these results further highlight that state-of-the-art long-term frequency stability is not required to achieve gate errors $<10^{-4}$.
Additionally, since the cavity drift rate changes slowly in time, feedforward compensation based on the last few measured changes could likely already greatly reduce the variation in detuning between recalibrations, even without a more linear drift.

\section{Error bars and fitting}

Error bars on state occupation probabilities $p_i$ are computed as 68\% Clopper--Pearson confidence intervals.
All fits are performed using weighted least-squares.
In most cases, error bars on fitted model parameters are the statistical standard error of the fit from the covariance matrix; this includes, for instance, Rabi, Ramsey and spin-echo coherence times, Raman scattering rates $\Gamma_{ij}$ and mean motional occupations $\bar{n}$.
For the Clifford gate fidelity $\mathcal{F}$ and Clifford error $r$, we report the error bar as the standard deviation of a non-parametric bootstrap resampling of the measured random sequences; the error bar is obtained from 1000 resamples, with the number of sequences at each depth fixed across the resamples.
The error bar on the clock Rabi frequency per unit systematic shift figure of merit $\xi^{(\rm{exp})}$ is given as the half-difference between separate fits of the data varying $B$ and $I$.
The error bar on the effective lattice depth is given as the half-difference between depths inferred from the two different trap frequencies of the two in-plane lattice directions.

\end{document}